\documentclass[aps,pre,twocolumn,showpacs,superscriptaddress]{revtex4-2}
\usepackage{amsmath,amssymb}
\usepackage{graphicx}
\usepackage{dcolumn}
\usepackage{bm}

\usepackage{xcolor}
\begin{document}

\title{Coupled Lateral and Transversal Subdiffusion of Nanoparticles in Confined Bilayer Membranes}
\author{Wei Zhang}
\email{wzhangph@cumt.edu.cn}
\affiliation{School of Materials Science and Physics, China University of Mining and Technology, Xuzhou 221116, China}

\author{Tong Cao}
\affiliation{School of Materials Science and Physics, China University of Mining and Technology, Xuzhou 221116, China}

\author{Yongfeng Huang}
\affiliation{School of Materials Science and Physics, China University of Mining and Technology, Xuzhou 221116, China}

\author{Chao Ye}
\affiliation{Wenzhou University of Technology, Wenzhou, 325000, China}

\date{\today}

\begin{abstract}
Native cellular membranes experience mechanical constraints that can suppress membrane fluctuations and modify nanoparticle transport. Using coarse-grained molecular dynamics simulations, we investigate the anomalous diffusion of fullerene nanoparticles embedded in phospholipid bilayers under tunable harmonic positional restraints applied to lipid molecules in the lateral membrane plane and along the bilayer normal. We characterize the lag-time-dependent diffusion coefficients and anomalous diffusion exponents, together with the observation-time-dependent relative standard deviations (RSDs) of the time-averaged mean-squared displacement (TAMSD). The nanoparticles exhibit subdiffusive motion over a broad range of lag times, with lateral diffusion approaching normal behavior at long times, whereas transverse motion remains subdiffusive over the investigated time window. Increasing either lateral or transverse restraint strength reduces the anomalous diffusion exponents and long-time diffusion coefficients, which decay exponentially with increasing constraint strength. Restraints applied along either direction also suppress nanoparticle mobility in the orthogonal direction, revealing coupled lateral and transverse transport. The RSD analysis further shows that confinement modifies trajectory-to-trajectory variability in a direction-dependent manner: transverse restraints predominantly enhance transverse TAMSD fluctuations, whereas lateral restraints have a stronger effect on lateral TAMSD fluctuations. A strong linear correlation between the long-time diffusivities of fullerenes and host lipids supports a close dynamical connection between nanoparticle transport and the mobility of the surrounding lipid matrix. These findings elucidate how anisotropic mechanical confinement regulates anomalous nanoparticle transport and its fluctuations in lipid bilayers, with potential implications for nanoparticle delivery, biosensing, and transport in mechanically heterogeneous cellular membranes.
\end{abstract}

\pacs{87.16.Dg, 05.40.-a, 61.48.+c, 67.40.Hf}

\maketitle

\section{\label{sec:intro}INTRODUCTION}
Biological membranes are heterogeneous, dynamically organized soft interfaces that form essential boundaries of cells and regulate mass transport, signal transduction, and molecular recognition between intracellular and extracellular compartments \cite{gupta2020nanoparticle}. In contrast to the relatively unconstrained lipid bilayers often studied in idealized in vitro systems, cellular membranes experience a range of mechanical constraints arising from cytoskeletal interactions, membrane protein crowding, adhesion to neighbouring structures, and membrane curvature \cite{turlier2019active,lemiere2016actin,baumgart2014dynamics}. These factors can influence membrane undulations, molecular organization, and lateral diffusion. In particular, experimental studies have demonstrated that the actin-based membrane skeleton can compartmentalize the plasma membrane and restrict lipid diffusion \cite{fujiwara2002hop}. Nanoparticles are increasingly investigated for biomedical applications, including drug delivery, phototherapy, and biosensing, and their interactions with lipid bilayers depend on their physicochemical properties and the surrounding membrane environment \cite{gupta2020nanoparticle}. Understanding how mechanical constraints affect nanoparticle diffusion in membranes is therefore important for elucidating the underlying biophysical mechanisms and informing the design of membrane-interacting nanomaterials for biomedical applications.

Lateral diffusion in lipid bilayers can deviate from classical Brownian motion and exhibit anomalous subdiffusion, for which the mean-squared displacement (MSD) scales with time as \(\langle \Delta r^2(t)\rangle \propto t^\alpha\), with \(0<\alpha<1\), over the relevant observation timescale \cite{metzler2016nonbrownian,krapf2015mechanisms}. Several physical mechanisms can contribute to this behaviour, including transient caging by neighbouring lipids, steric hindrance from membrane proteins or other obstacles, and transient trapping in lipid domains or near domain boundaries. Molecular dynamics simulations provide a powerful means of investigating these mechanisms at the molecular level. In particular, simulations combined with generalized Langevin equation analyses have revealed how transient caging, molecular memory effects, and membrane phase influence short-time lipid dynamics \cite{kneller2011communication,malik2025simulation}. The observed diffusion regime can also depend on the temporal correlations of molecular motion, with anomalous diffusion potentially crossing over to normal diffusion at longer timescales \cite{molina2018crossover}. Experimental studies of supported and live-cell membranes likewise reveal non-Brownian diffusion associated with membrane heterogeneity and compartmentalization, although the observed diffusion regimes depend on the membrane system and observation timescale \cite{metzler2016nonbrownian,chai2022heterogeneous,ratto2003anomalous}.

Beyond the ensemble-averaged mean-squared displacement (EAMSD), single-particle tracking enables the analysis of the time-averaged mean-squared displacement (TAMSD) along individual trajectories, providing a means of investigating ergodic properties of diffusive processes \cite{metzler2014anomalous}. For ergodic processes, the TAMSD converges to the corresponding EAMSD in the long-observation-time limit under appropriate conditions, whereas weakly nonergodic processes can exhibit persistent discrepancies between time and ensemble averages \cite{akimoto2014statistical,uneyama2015fluctuation,liang2023nonergodicity}. The relative standard deviation (RSD) of TAMSD values across trajectories provides a useful measure of trajectory-to-trajectory fluctuations and can serve as an indicator of ergodicity breaking when interpreted within an appropriate stochastic framework \cite{akimoto2011non,Miyaguchi2011Intrinsic,yamamoto2017sciadv}. Nonergodic behaviour can arise from several mechanisms, including broadly distributed trapping times and temporally fluctuating diffusivity, which prevent time averages from reliably reproducing ensemble averages over experimentally accessible observation windows. For membrane-associated species, heterogeneous lipid environments and dynamic protein–lipid interactions can contribute to such fluctuations in diffusivity \cite{akimoto2011non,yamamoto2017sciadv}. However, how externally imposed mechanical confinement jointly influences anomalous diffusion exponents and ergodicity-breaking signatures in nanoparticles embedded within lipid bilayers remains insufficiently understood.

In vivo single-particle tracking experiments have revealed anomalous subdiffusion and weak ergodicity breaking in lipid granules within living cells \cite{jeon2011vivo}. In crowded membrane environments, steric hindrance from proteins and heterogeneous membrane nanostructures can give rise to anomalous diffusion, with the observed transport regime depending on obstacle density and the relevant spatial and temporal scales \cite{liu2022heterogeneous,horton2010development,krapf2015mechanisms}. The crossover from anomalous to normal diffusion can be captured by stochastic models incorporating tempered temporal correlations, which describe anomalous dynamics at shorter timescales and normal diffusion asymptotically at longer timescales under appropriate conditions \cite{molina2018crossover}. Although previous experimental and theoretical studies have investigated how membrane heterogeneity and crowding influence anomalous transport \cite{coker2019controlling,krapf2015mechanisms}, how these effects interact with externally imposed mechanical confinement to regulate diffusion and its crossover timescale remains insufficiently understood.

Phospholipid molecules in lipid bilayers can exhibit anomalous subdiffusion over a broad range of observation times, with the observed dynamics depending on lipid composition, membrane phase, and cholesterol content \cite{jeon2012anomalous}. Potential mechanisms underlying this behaviour include viscoelastic memory effects and stochastic trapping with broadly distributed residence times, which can produce distinct signatures in time-averaged mean-squared displacements and their fluctuations \cite{akimoto2011non,jeon2012anomalous}. More generally, spatial variations in local mobility can influence particle displacement statistics and generate non-Gaussian step-size distributions in heterogeneous media \cite{bustos2022distributed}. In membrane systems, such heterogeneity may arise from lipid-phase coexistence, membrane domains, or nonuniform distributions of membrane proteins, although these specific sources require membrane-focused supporting references. Analyses of single-particle trajectories, including cross-correlations between tracked particles and relative mean-squared displacements, can help distinguish independent motion from correlated or collective transport; however, identifying the underlying mechanism generally requires complementary evidence and appropriate controls.

Membrane composition, particularly cholesterol content, strongly influences bilayer structure, mechanics, and molecular dynamics. Cholesterol modulates lipid packing, membrane order, and lateral mobility, and can promote liquid-ordered phases under appropriate compositional and thermodynamic conditions \cite{metzler2016nonbrownian,chai2022heterogeneous,wang2016dppc}. Spatial heterogeneity in lipid mobility can arise from membrane organization and phase behaviour, potentially producing transient restrictions to diffusion and anomalous transport over specific spatial and temporal scales \cite{malik2025simulation,chai2022heterogeneous,wang2016dppc}. Coarse-grained molecular-dynamics models, including MARTINI and other lipid-specific force fields, reduce computational cost and enable simulations over longer timescales than are typically accessible to all-atom approaches. Depending on the model and its parameterization, these simulations can capture selected bilayer structural properties, phase behaviour, mechanical responses, and lateral lipid diffusion, with their accuracy assessed against experimental or atomistic reference data \cite{wang2016dppc,curtis2013molecular,guo2016peroxidised,siewert2004coarse,john2001coarse,wang2010systematically}. In parallel, microfluidic platforms can facilitate controlled experiments on artificial cell membranes \cite{yahyazadeh2025microfluidic}. Combining validated molecular simulations with such experimental approaches provides a promising route to investigating how externally imposed mechanical constraints influence membrane structure and molecular transport.

Many studies have investigated nanoparticle–membrane interactions using simplified model membranes, whereas biological membranes are mechanically coupled to their surroundings through substrate adhesion, cytoskeletal interactions, and contacts with neighbouring cells. These constraints can alter membrane undulations and effective mechanical responses, potentially influencing the transport of membrane-associated molecules and nanoparticles; however, the magnitude and nature of these effects depend on the type and strength of the constraint \cite{metzler2016nonbrownian,chai2022heterogeneous,coker2019controlling}. Molecular-dynamics simulations have been used to investigate the partitioning, insertion, and translocation of nanoparticles across model lipid membranes, while complementary studies of liposomes and lipid-based nanocarriers have examined the interactions between membrane components and encapsulated or associated compounds \cite{smith2018nanoparticle,badhe2023elucidating,miles2024unravelling,schlattmann2024molecular,parchekani2022design}. These studies provide a foundation for understanding nanoparticle-membrane interactions, but they do not establish how externally imposed mechanical constraints affect nanoparticle mobility within a bilayer. In particular, the extent to which suppressing membrane fluctuations, independently of direct steric obstruction, modifies nanoparticle transport remains an important question. Systematic simulations that isolate lateral and transverse mechanical constraints could help clarify these effects and their consequences for intramembrane mobility and translocation.

Despite this broader body of knowledge, several important questions remain unresolved. First, how do directional mechanical constraints, applied either along the bilayer normal (transverse confinement) or within the membrane plane (lateral confinement), affect the anomalous diffusion exponents and long-time diffusion coefficients of fullerene nanoparticles embedded in phospholipid bilayers? Second, how does nanoparticle mobility depend quantitatively on constraint strength when mechanical confinement suppresses membrane fluctuations? Third, do lateral and transverse constraints produce equivalent effects on nanoparticle dynamics, or do they lead to direction-dependent responses in the anomalous diffusion exponents and in the relative standard deviations (RSDs) of the TAMSD? Finally, to what extent is nanoparticle transport dynamically coupled to the mobility of the surrounding lipid matrix?

To address these questions, we perform extensive coarse-grained molecular dynamics simulations of fullerene nanoparticles embedded in phospholipid bilayers subjected to tunable harmonic positional restraints on the lipid molecules, applied either along the bilayer normal or within the membrane plane. We characterize nanoparticle transport by analyzing the lag-time dependence of the EAMSD and the associated anomalous diffusion exponents and effective diffusion coefficients. We further quantify trajectory-to-trajectory variability using the observation-time-dependent RSDs of the TAMSD. By establishing quantitative scaling relationships between constraint strength and long-time nanoparticle diffusion coefficients, comparing the effects of lateral and transverse confinement, and examining correlations between lipid and nanoparticle mobility, we elucidate how anisotropic mechanical constraints regulate nanoparticle transport and its fluctuations through dynamical coupling with the surrounding lipid matrix. These findings advance the understanding of anomalous nanoparticle diffusion in mechanically constrained membrane environments and may inform future studies of nanoparticle transport in cellular membranes and the development of membrane-based biosensors and nanomedicine strategies.

\section{\label{sec:methods}METHODS}

We performed coarse-grained molecular dynamics (CGMD) simulations using the MARTINI force field \cite{marrink2007martini,monticelli2008martini} to investigate C$_{60}$ fullerene nanoparticles interacting with phospholipid bilayers (Fig.~1(a)). The C$_{60}$ nanoparticles were modeled using the coarse-grained fullerene representation described by Monticelli \cite{monticelli2012c60}. Two phospholipids commonly found in Gram-negative bacteria were considered: the outer membrane was modeled as pure POPE, and the inner membrane as a POPE/POPG mixture (3:1 molar ratio) \cite{murzyn2005pepg,zhao2008pepg}. The bilayer contained 2661 POPE and 380 POPG molecules. A total of 256 C$_{60}$ nanoparticles were initially placed randomly above the bilayer (Fig.~1(b)). The system was solvated with 66,176 MARTINI water beads in a simulation box measuring $30 \times 30 \times 15$~nm$^3$.

All simulations were performed using GROMACS 5.1.5 with the MARTINI coarse-grained force field \cite{marrink2007martini,monticelli2008martini,monticelli2012c60}. The temperature was maintained at 310~K using the velocity-rescaling thermostat \cite{bussi2007rescale}. Long-range electrostatic interactions were calculated using the particle-mesh Ewald (PME) method \cite{darden1993pmewald,essmann1995pmewald}, with a grid spacing of 0.12~nm. The van der Waals interaction cutoff was set to 1.2~nm. Production simulations were performed in the NPT ensemble at a target pressure of 1~bar using the Parrinello-Rahman barostat \cite{parrinello1981press}.

After approximately $30~\mu\mathrm{s}$ of simulation, the system reaches a steady state, and the fullerene nanoparticles all migrate from the aqueous phase into the bilayer. From the top-view perspective of the phospholipid bilayer plane, the fullerene nanoparticles are uniformly dispersed, as shown in Fig.~1(c). The process of fullerene nanoparticles entering the phospholipid bilayer is presented in Figs.~S1 and S2(a) in the Supplemental Material. Particle trajectories $r(t)$ were extracted from the CGMD simulations. Diffusion analysis was performed over an 800~ns window following $30~\mu\mathrm{s}$ of equilibration. Each condition was independently simulated at least five times, yielding no fewer than $10^6$ data points per diffusion calculation to ensure robust statistics. 

\begin{figure}[htb]
\includegraphics[height=5.2cm]{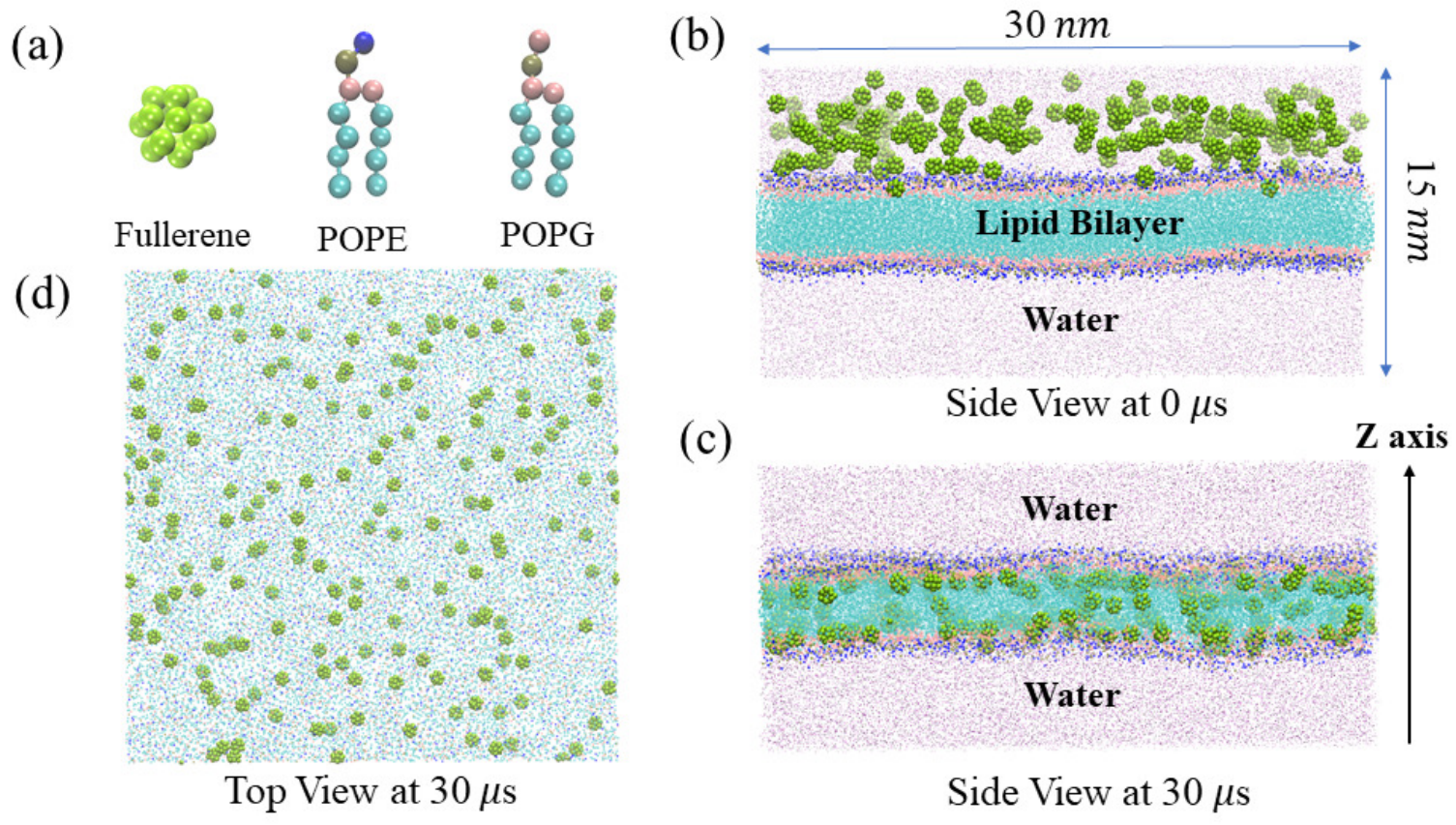}
\caption{(a) Coarse-grained representations of fullerene, POPE, and POPG molecules. (b) Side view of the fullerene nanoparticle-phospholipid bilayer system at the initial time. The double-headed arrows indicate the dimensions of the simulation box. (c) Side view of the fullerene nanoparticle-phospholipid bilayer system at $30~\mu\mathrm{s}$. (d) Top view of the system at $30~\mu\mathrm{s}$.}
\end{figure}

Along the bilayer normal, the nanoparticle probability distribution exhibits an M-shaped profile, as shown in Fig. 2(a). Nanoparticles preferentially occupy the two interfacial regions between the lipid headgroups and acyl chains, whereas their probability of residing in the hydrophobic bilayer core is markedly lower. The underlying free-energy landscape is reconstructed from the equilibrium positional distribution using the Boltzmann relation, \(P(z)\propto \exp[-U(z)/(k_{\mathrm{B}}T)]\). The resulting dimensionless free-energy profile, \(-U(z)/(k_{\mathrm{B}}T)\), exhibits two minima near the lipid–water interfaces and a moderate free-energy barrier at the bilayer centre (see Fig.~S2(b) in the Supplemental Material). The substantial free-energy penalties near the bilayer-water boundaries suppress nanoparticle escape into the aqueous phase, consistent with the stable retention of fullerenes within the bilayer throughout the simulations. We note that the C$_{60}$ fullerenes remain embedded within the phospholipid bilayer throughout the simulated 800 ns trajectories. As shown by the transverse probability distribution and the corresponding free-energy profile (Supplementary Fig. S2(b)), the nanoparticles preferentially occupy two interfacial regions near the headgroup–acyl-chain boundaries. The free-energy barrier in the central hydrophobic region disfavors complete translocation across the bilayer into the opposite aqueous compartment on the simulated timescale. Nevertheless, the nanoparticles can undergo finite-amplitude transverse positional fluctuations within the bilayer interior, including motion within the interfacial free-energy wells and potentially transitions between them. These transverse displacements can exceed the diameter of an individual C$_{60}$ molecule without requiring complete translocation across the membrane.

Anisotropic harmonic position restraints are used to control the mechanical confinement of the lipid bilayer. All MARTINI beads belonging to each phospholipid molecule are restrained, whereas the fullerene nanoparticles remain unrestrained. The lateral and transverse restraint force constants, \(k_\parallel\) and \(k_\perp\), respectively, serve as control parameters to quantify the effects of bilayer confinement on nanoparticle diffusion. These force constants determine the strength of the restoring force acting on lipid beads displaced from their reference positions, which remain fixed throughout the production simulations. The lateral restraint constant \(k_\parallel\) penalizes bead displacements within the bilayer plane (\(xy\) plane), whereas the transverse restraint constant \(k_\perp\) penalizes displacements along the bilayer normal (\(z\) direction). Direction-dependent restraints are implemented using the GROMACS \texttt{position\_restraints} mechanism by assigning separate force constants to the \(x\), \(y\), and \(z\) components, \(f_{cx}\), \(f_{cy}\), and \(f_{cz}\), respectively. For lateral confinement, equal, nonzero force constants are assigned to \(f_{cx}\) and \(f_{cy}\), while \(f_{cz}=0\). For transverse confinement, a nonzero force constant is assigned only to \(f_{cz}\), with \(f_{cx}=f_{cy}=0\).

\section{\label{sec:results}RESULTS}

\subsection{\label{sec:diffusion-msd}Ensemble-averaged mean-squared displacement, time-averaged mean-squared displacement and relative standard deviation}

The ensemble-averaged mean-squared displacement (EAMSD) of nanoparticles within the phospholipid bilayer is defined as
\begin{equation}
\langle \Delta \mathbf r^2(\tau) \rangle = \big\langle |\mathbf{r}_i(\tau) - \mathbf{r}_i(0)|^2 \big\rangle_{i},
\label{eq:Delt}
\end{equation}
where $\mathbf{r}_i(0)$ denotes the position of the $i$th fullerene nanoparticle at time $0$, and $\tau$ is the lag time. The notation $\langle \cdots \rangle$ represents the ensemble average. In this work, we separately analyze the lateral ensemble-averaged mean-squared displacement, $\mathrm{EAMSD}_\parallel$, within the bilayer plane and the transverse ensemble-averaged mean-squared displacement, $\mathrm{EAMSD}_\perp$, normal to the bilayer plane.

\begin{figure}[htb]
\includegraphics[height=6.8cm]{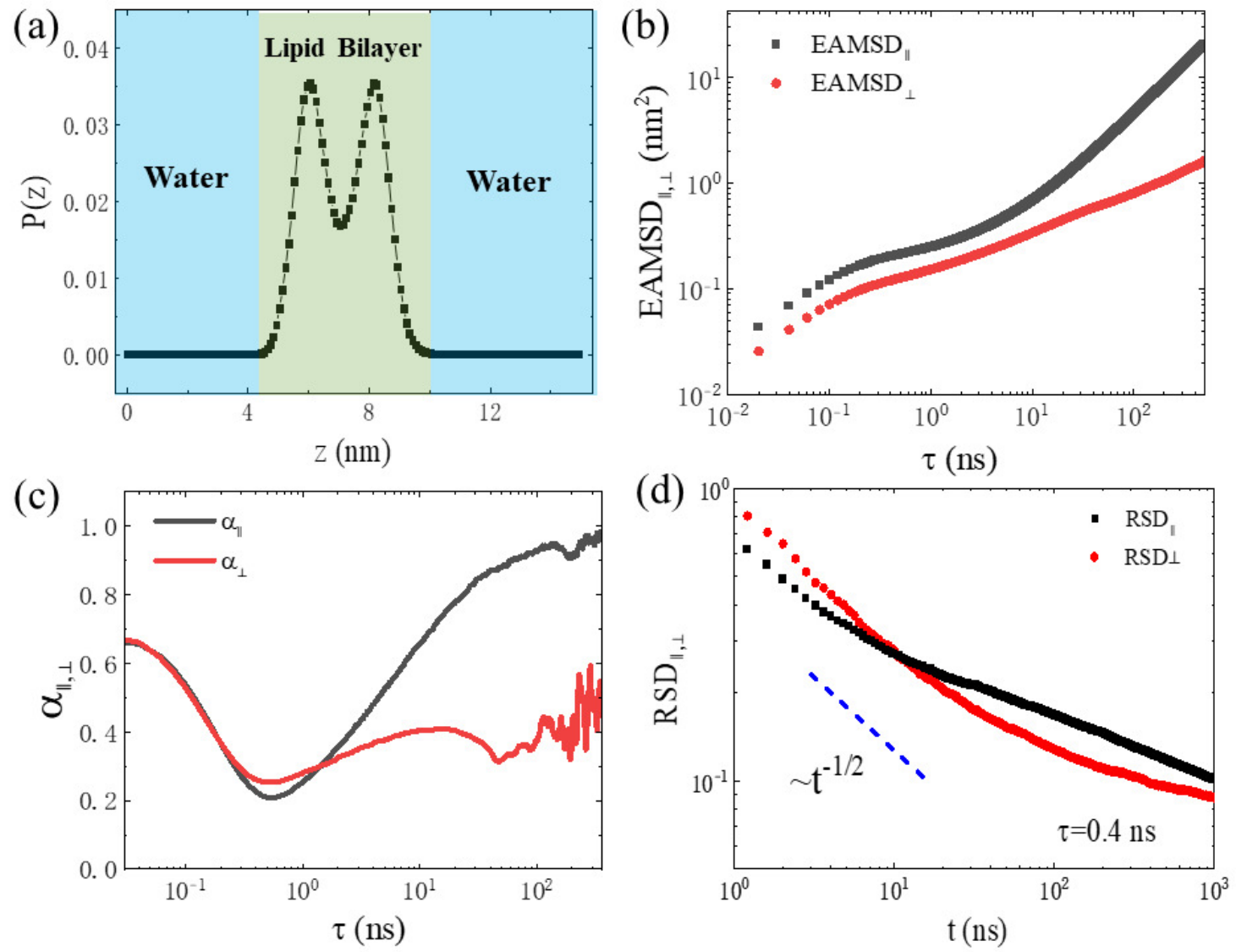}
\caption{ (a) Probability distribution of fullerene nanoparticles along the $z$ axis, perpendicular to the lipid bilayer surface. (b) Lateral and transverse ensemble-averaged mean-squared displacements, $\mathrm{EAMSD}_{\parallel}$ and $\mathrm{EAMSD}_{\perp}$, respectively, as functions of the lag time $\tau$ for fullerene nanoparticles in an unconfined phospholipid bilayer. (c) Lateral and transverse diffusion exponents, $\alpha_{\parallel}$ and $\alpha_{\perp}$, respectively, as functions of $\tau$ in the unconfined bilayer. The vertical axis for diffusion exponent \(\alpha\) is linear; the horizontal lag-time axis is logarithmic. (d) Relative standard deviations (RSDs) of the lateral and transverse time-averaged mean-square displacements (TAMSDs), $\mathrm{RSD}_{\parallel}$ and $\mathrm{RSD}_{\perp}$, respectively, as functions of the observation time $t$. The blue dotted line is included as a reference.}
\end{figure}

Figure 2(b) shows the lag-time dependence of the ensemble-averaged mean-squared displacements (EAMSDs), $\mathrm{EAMSD}_{\parallel}$ and $\mathrm{EAMSD}_{\perp}$, of fullerene nanoparticles in an unconfined phospholipid bilayer. As the lag time $\tau$ increases, $\mathrm{EAMSD}_{\parallel}$ exhibits nonlinear growth with three distinct temporal regimes: short lag times ($\tau \lesssim 0.2\ \mathrm{ns}$), intermediate lag times ($0.2\ \mathrm{ns} \lesssim \tau \lesssim 1.5\ \mathrm{ns}$), and long lag times ($\tau \gtrsim 1.5\ \mathrm{ns}$). Compared with the long-time regime, $\mathrm{EAMSD}_{\parallel}$ grows more slowly at short lag times, while its rate of increase becomes minimal in the intermediate regime, where the curve exhibits an approximate plateau. In contrast, $\mathrm{EAMSD}_{\perp}$ also increases nonlinearly with $\tau$ but shows no clear plateau.

As shown in Fig. 2(b), $\mathrm{EAMSD}_{\parallel}$ is substantially larger than $\mathrm{EAMSD}_{\perp}$, indicating that nanoparticle motion is predominantly lateral, with comparatively limited transverse displacement. This anisotropic behavior is consistent with the quasi-two-dimensional geometry of the phospholipid bilayer, which favors motion within the membrane plane over motion along the bilayer normal.

The lateral and transverse EAMSDs are assumed to follow anomalous diffusion scaling relations,
\begin{equation}
\langle \Delta \mathbf r_{\parallel}^{2}(\tau) \rangle = 4D_\parallel \tau^{\alpha_\parallel},
\label{eq:Mpara}
\end{equation}
\begin{equation}
\langle \Delta \mathbf r_{\perp}^{2}(\tau) \rangle = 2D_\perp \tau^{\alpha_\perp},
\label{eq:Mperp}
\end{equation}
where $D_{\parallel}$ and $D_{\perp}$ are the effective diffusion coefficients, and $\alpha_{\parallel}$ and $\alpha_{\perp}$ are the corresponding diffusion exponents for lateral and transverse motion, respectively. The cases $\alpha < 1$, $\alpha= 1$, and $\alpha > 1$ correspond to subdiffusion, normal diffusion, and superdiffusion, respectively.

The lateral and transverse diffusion exponents $\alpha_\parallel$ and $\alpha_\perp$ are computed as the slope in log-log scale~\cite{metzler2014anomalous,goswami2024anomalous},
\begin{equation}
\alpha_{\parallel,\perp}(\tau)
=
\frac{\partial \log \langle \Delta \mathbf r_{\parallel,\perp}^{2}(\tau) \rangle}
{\partial \log \tau}.
\end{equation}
Figure 2(c) shows the lag-time dependence of the diffusion exponents $\alpha_{\parallel}$ and $\alpha_{\perp}$ for fullerene nanoparticles in an unconfined phospholipid bilayer. At short lag times, the two exponents are nearly identical, with values of approximately $0.66$. For $\tau \lesssim 0.2~\mathrm{ns}$, the two curves overlap, indicating that $\alpha_{\parallel} \approx \alpha_{\perp}$. As $\tau$ increases, both exponents gradually decrease, reaching their minimum values at $\tau \approx 0.56~\mathrm{ns}$, where $\alpha_{\parallel,\min} \simeq 0.21$ and $\alpha_{\perp,\min} \simeq 0.25$. Beyond this point, both exponents increase with increasing lag time. Specifically, $\alpha_{\parallel}$ rises from approximately $0.21$ to $1$, whereas $\alpha_{\perp}$ increases from approximately $0.25$ and approaches an average value of about $0.4$. In the intermediate-time regime ($0.2~\mathrm{ns} \lesssim \tau \lesssim 1.5~\mathrm{ns}$), $\alpha_{\perp} > \alpha_{\parallel}$; at longer lag times ($\tau \gtrsim 1.5~\mathrm{ns}$), this relationship reverses, with $\alpha_{\parallel} > \alpha_{\perp}$. At $\tau \simeq 500~\mathrm{ns}$, $\alpha_{\parallel}$ reaches unity and subsequently exhibits a plateau near $1$, suggesting a crossover from short-time subdiffusion to long-time normal diffusion in the lateral direction. In contrast, $\alpha_{\perp}$ remains below $1$ throughout the investigated interval ($0 < \tau < 800~\mathrm{ns}$), indicating persistent subdiffusive behavior in the transverse direction over the entire range of lag times examined.

The nonmonotonic dependence of the diffusion exponent $\alpha(\tau)$ on lag time reflects a sequence of distinct dynamical regimes for fullerene nanoparticles embedded in the lipid bilayer. At short lag times ($\tau \lesssim 0.2~\mathrm{ns}$), nanoparticles undergo localized, intracage motion within transient cavities formed by lipid fluctuations, yielding comparable subdiffusive exponents, $\alpha_{\parallel}$ and $\alpha_{\perp}$, of approximately $0.66$. As the lag time enters the intermediate regime ($0.2~\mathrm{ns} \lesssim \tau \lesssim 1.5~\mathrm{ns}$), nanoparticles become increasingly confined within dynamically evolving lipid cages. This transient caging restricts large-amplitude displacements and drives the diffusion exponents toward their minimum values, $\alpha_{\parallel,\min} \simeq 0.21$ and $\alpha_{\perp,\min} \simeq 0.25$, giving rise to the descending branch of the nonmonotonic $\alpha(\tau)$ curves. The approximate plateau in $\mathrm{EAMSD}_{\parallel}$ provides additional evidence of strongly restricted lateral displacement in this regime. At longer lag times ($\tau \gtrsim 1.5~\mathrm{ns}$), nanoparticles may escape their transient cages and undergo hop-like displacements between neighboring regions, leading to partial recovery of their mobility and a subsequent increase in the diffusion exponents. In the lateral direction, $\alpha_{\parallel}$ eventually approaches unity, consistent with a crossover to normal diffusion within the bilayer plane. By contrast, transverse motion remains more strongly restricted by the finite bilayer thickness, and $\alpha_{\perp}$ saturates at a subunit value without reaching unity over the investigated time interval. 

The persistent subdiffusive behavior of transverse motion is consistent with the reconstructed free-energy landscape along the bilayer normal. The two interfacial free-energy minima favor nanoparticle localization near the lipid headgroup–tail interfaces (see Fig. S2(b) in the Supplemental Material). Although nanoparticles can fluctuate locally around these minima, traversing the bilayer along the $z$ axis requires crossing the central free-energy barrier. This barrier suppresses large-amplitude transverse displacements, contributing to the sustained subdiffusive behavior of $\mathrm{EAMSD}_{\perp}$ over the simulated lag-time window.

In the intermediate-time regime ($0.2~\mathrm{ns} \lesssim \tau \lesssim 1.5~\mathrm{ns}$), $\mathrm{EAMSD}_{\parallel}$ exhibits a distinct plateau. For $\tau \gtrsim 1.5~\mathrm{ns}$, the plateau disappears, accompanied by a reversal in the relative magnitudes of $\alpha_{\parallel}$ and $\alpha_{\perp}$. This behavior is consistent with the onset of inter-cage nanoparticle transport following escape from transient lipid cages. In contrast, $\mathrm{EAMSD}_{\perp}$ exhibits no comparable plateau over the entire simulated lag-time interval ($0 < \tau < 800~\mathrm{ns}$).

We emphasize that all transverse ensemble-averaged mean-squared displacements ($\mathrm{EAMSD}_{\perp}$) reported in this work are calculated in the laboratory (simulation-box) frame rather than relative to the instantaneous local membrane midplane. Accordingly, the measured nanoparticle displacements along the $z$ axis reflect not only motion relative to the surrounding lipid environment but also contributions from global bilayer translation and collective membrane undulations and thickness fluctuations, to the extent that these affect the laboratory-frame coordinates. These additional contributions can obscure a plateau associated with transient confinement of individual nanoparticles within the bilayer interior, helping to explain why no clear saturation plateau is observed for the unconfined bilayer.

We adopt the laboratory frame for two main reasons. First, laboratory-frame trajectories provide a useful basis for comparison with single-particle-tracking experiments, in which particle positions are generally measured relative to an external imaging frame and may therefore reflect both particle motion and collective membrane dynamics. Second, our objective is to characterize the net nanoparticle transport under harmonic positional restraints applied to the phospholipids. These restraints can alter both nanoparticle motion relative to the surrounding lipids and collective membrane fluctuations; the laboratory-frame EAMSD captures their combined influence on the measured transport. By contrast, calculating displacements relative to the instantaneous local membrane midplane would remove some contributions from collective membrane motion, with the precise extent of this removal depending on how the local midplane is defined and tracked. Although such a reference frame would help isolate nanoparticle motion relative to the membrane, it would also exclude some collective fluctuation effects that may themselves depend on the confinement strength. We therefore use the laboratory frame as our primary reference frame. A complementary analysis of mean-squared displacements relative to the instantaneous membrane midplane would be a valuable direction for future work to disentangle nanoparticle motion from collective membrane dynamics.

Particle motion in heterogeneous and crowded environments, including elastic gels, cellular cytoplasm, and biofilms, can exhibit anomalous diffusion and deviations from ergodic behavior \cite{metzler2014anomalous,uneyama2015fluctuation,goswami2024anomalous}. Although the ensemble-averaged mean-squared displacement (EAMSD) provides valuable information about particle dynamics, it does not establish whether time and ensemble averages are equivalent. To further characterize the dynamics of fullerene nanoparticles within phospholipid bilayers, we therefore calculate the time-averaged mean-squared displacement (TAMSD), which allows us to examine trajectory-to-trajectory fluctuations and assess the relationship between time and ensemble averages. The TAMSD is defined as
\begin{equation}
\overline{\delta^2(\tau,t)}
=
\frac{1}{t-\tau}
\int_0^{t-\tau}
\left|
\mathbf{r}(t'+\tau)-\mathbf{r}(t')
\right|^2
\,\mathrm{d}t',
\end{equation}
where $\tau$ and $t$ denote the lag time and observation time, respectively, and $\mathbf{r}(t)$ is the nanoparticle position at time $t$. For an ergodic process, the TAMSD converges to the corresponding EAMSD in the long-observation-time limit, under appropriate conditions \cite{akimoto2014statistical,metzler2014anomalous}. Persistent differences between time- and ensemble-averaged observables may indicate ergodicity breaking, depending on the properties of the process and the limiting behavior of these averages \cite{uneyama2015fluctuation,metzler2014anomalous}.

By comparing the EAMSD and TAMSD at different lag times, we find that the two quantities differ appreciably at short lag times ($\tau \lesssim 100~\mathrm{ns}$), whereas they approximately overlap at longer lag times ($\tau \gtrsim 100~\mathrm{ns}$) (see Figs. S3(a) and S3(b) in the Supplemental Material). This observation indicates that the time- and ensemble-averaged measures differ more strongly at short lag times than at long lag times. However, their approximate overlap at longer lag times does not establish that the nanoparticle dynamics become ergodic for $\tau \gtrsim 100~\mathrm{ns}$, because ergodicity requires convergence of the relevant time averages to their ensemble counterparts in the appropriate long-observation-time limit.

To characterize TAMSD fluctuations and their dependence on the observation time, we calculate the relative standard deviation (RSD), which quantifies the dispersion of TAMSD values across independent trajectories relative to their mean \cite{yamamoto2017sciadv,uneyama2015fluctuation,liang2023nonergodicity}. The RSD is defined as
\begin{equation}
R(t,\tau)
=
\frac{
\sqrt{
\left\langle
\overline{\delta^2(\tau,t)}^{\,2}
\right\rangle
-
\left\langle
\overline{\delta^2(\tau,t)}
\right\rangle^{2}
}
}{
\left\langle
\overline{\delta^2(\tau,t)}
\right\rangle
},
\end{equation}
where the angle brackets denote an average over independent trajectories or realizations. The RSD characterizes the relative magnitude of TAMSD fluctuations and provides insight into how these fluctuations vary with observation time \cite{Miyaguchi2011Intrinsic,Miyaguchi2011Ultraslow,he2008prl}. For ergodic diffusion processes with sufficiently rapid temporal decorrelation, the RSD typically decays asymptotically as $R(t,\tau)\propto t^{-1/2}$ at fixed $\tau$ as $t$ becomes large \cite{uneyama2015fluctuation}. This scaling serves as a useful reference, although its applicability depends on the underlying stochastic process and its temporal correlations.

The lateral and transverse relative standard deviations, $\mathrm{RSD}_{\parallel}$ and $\mathrm{RSD}_{\perp}$, are calculated separately from the corresponding TAMSDs. Figure 2(d) and Fig. S3(c) show the RSDs as functions of observation time at lag times of $\tau=0.4~\mathrm{ns}$ and $\tau=2~\mathrm{ns}$, respectively. At both lag times, the RSDs decay more slowly than the reference scaling $t^{-1/2}$, indicating that relative TAMSD fluctuations persist over the observation-time window examined. This behavior is consistent with slowly relaxing trajectory-to-trajectory variability, but does not by itself establish nonergodicity. In contrast, Fig. S3(d) shows the RSDs at $\tau=200~\mathrm{ns}$, where they follow an approximate $t^{-1/2}$ scaling, consistent with the expected behavior of many ergodic diffusion processes. These results indicate that the relaxation of TAMSD fluctuations depends on the lag time, with slower decay at short lag times and more conventional scaling at the longer lag time examined.

At $\tau=0.4~\mathrm{ns}$, $\mathrm{RSD}_{\perp}$ exceeds $\mathrm{RSD}_{\parallel}$ for observation times $t \lesssim 10~\mathrm{ns}$, whereas the opposite ordering occurs for $t \gtrsim 10~\mathrm{ns}$ (see Fig. 2(d)). The two RSD curves therefore cross at approximately $t=10~\mathrm{ns}$, marking a reversal in the relative magnitudes of the transverse and lateral TAMSD fluctuations. Before this crossover, the transverse TAMSDs exhibit greater relative variability across trajectories; afterward, the lateral TAMSDs exhibit greater relative variability. A similar crossover is observed at $\tau=2~\mathrm{ns}$ (see Fig. S3(c)). By contrast, at $\tau=200~\mathrm{ns}$, the lateral and transverse RSDs exhibit approximately $t^{-1/2}$ scaling without a comparable crossover (see Fig. S3(d) in the Supplemental Material).

\subsection{\label{sec:transverse-constraint}Influence of the Transverse Constraint of Phospholipid Molecules on the Diffusion Dynamics of Fullerene Nanoparticles}

In realistic cellular environments, membranes are often subjected to constraints arising from external or internal factors, such as proximity to substrates, rigid boundaries, or pathological conditions, all of which restrict the mobility of lipid molecules \cite{coker2019controlling,metzler2016nonbrownian,chai2022heterogeneous}. Figures 3(a) and 3(b) show the lag-time dependence of the $\mathrm{EAMSD}_\parallel$ and the $\mathrm{EAMSD}_\perp$ of nanoparticles in bilayers subjected to different transverse constraint constants. The reduced transverse constraint constant is defined as $k_\perp^* = k_\perp / k_0$, where $k_0 = 1~\mathrm{kJ/(mol \cdot nm^2)}$. The case $k_\perp^* = 0$ corresponds to an unconfined membrane. As $k_\perp^*$ increases, both $\mathrm{EAMSD}_\parallel$ and $\mathrm{EAMSD}_\perp$ decrease, indicating that transverse confinement suppresses not only transverse nanoparticle diffusion but also lateral diffusion. Restricting the out-of-plane mobility of the bilayer reduces the cooperative motion of lipid molecules and suppresses membrane fluctuations, thereby weakening the lateral diffusion of the nanoparticles.

\begin{figure}[htb]
\includegraphics[height=6.8cm]{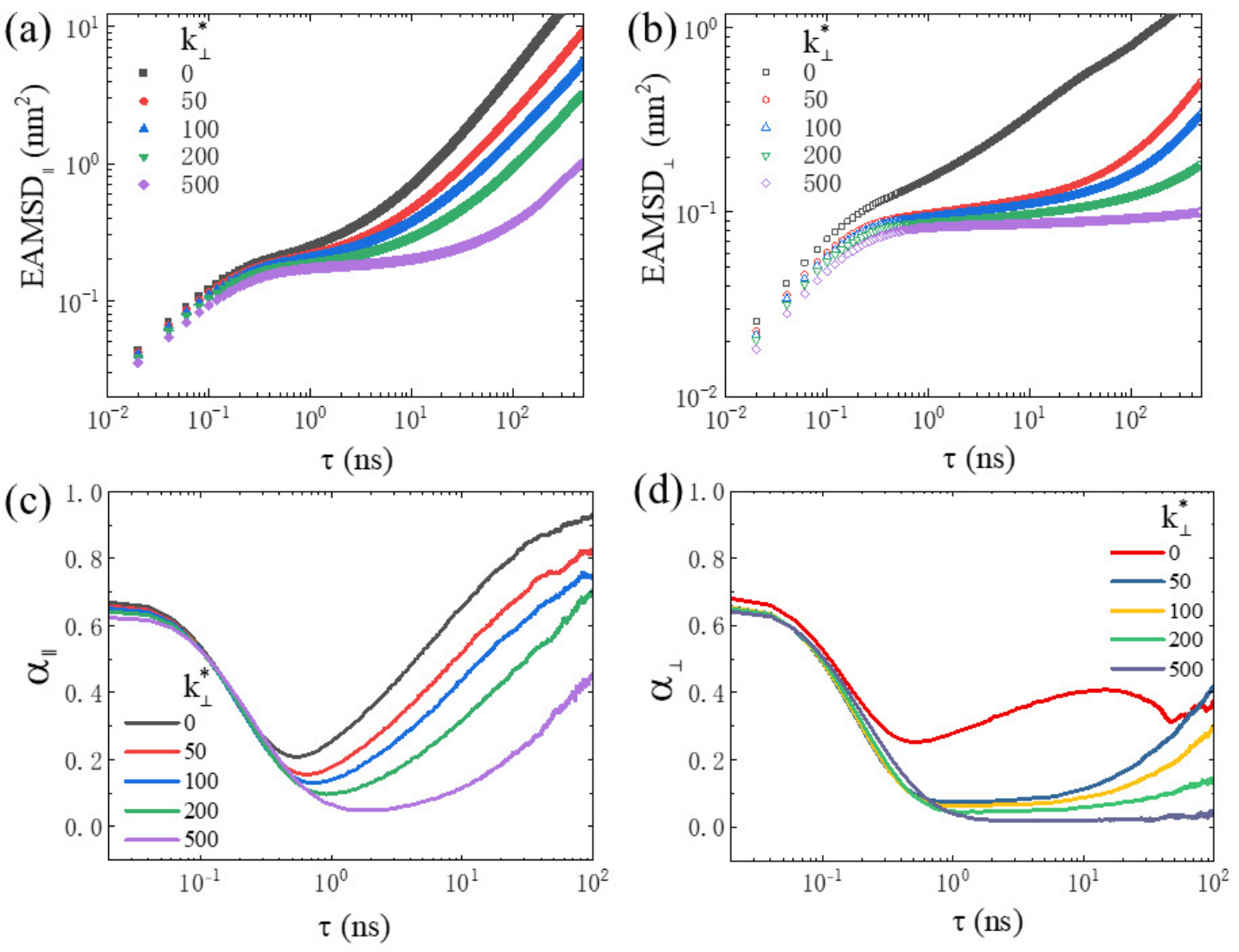}
\caption{(a) Lateral ensemble-averaged mean-squared displacement $\mathrm{EAMSD}_\parallel$ and (b) transverse ensemble-averaged mean-squared displacement $\mathrm{EAMSD}_\perp$ of fullerene nanoparticles in phospholipid bilayers subjected to different transverse constraint constants $k_\perp^*$, plotted as functions of lag time $\tau$. (c) Lateral diffusion exponent $\alpha_\parallel$ and (d) transverse diffusion exponent $\alpha_\perp$ under the same conditions as functions of $\tau$. The vertical axis for diffusion exponent \(\alpha\) is linear; the horizontal lag-time axis is logarithmic.}
\end{figure}

At short lag times, the influence of $k_\perp^*$ on $\mathrm{EAMSD}_\parallel$ and $\mathrm{EAMSD}_\perp$ is weak. As $\tau$ increases, the effect of $k_\perp^*$ becomes progressively more pronounced. This behavior can be attributed to transient caging by neighboring lipid molecules at short times, where the constraint has little influence on nanoparticle motion. At longer times, nanoparticles escape from these cages and undergo hop-like diffusion over larger distances, so that the confinement-induced restriction of lipid mobility significantly suppresses nanoparticle diffusion.

Figures 3(c) and 3(d) present the lag-time dependence of the lateral diffusion exponent $\alpha_\parallel$ and the transverse diffusion exponent $\alpha_\perp$ for nanoparticles under different transverse constraint constants. For $\tau \lesssim 0.3$~ns, $k_\perp^*$ has little effect on $\alpha_\parallel$, while for $\tau \lesssim 0.1$~ns its effect on $\alpha_\perp$ is also negligible. In the long-time regime, the diffusion exponents $\alpha_{\parallel,\perp}$ in confined membranes remain below unity, and both $\alpha_\parallel$ and $\alpha_\perp$ decrease with increasing $k_\perp^*$. These results demonstrate that transverse confinement enhances the subdiffusive character of nanoparticle motion in both the lateral and transverse directions.

As shown in Figs. 2(b) and 3(b), the transverse ensemble-averaged mean-squared displacement, $\mathrm{EAMSD}_\perp$, of the unconfined bilayer ($k_\perp^*=0$) exhibits subdiffusive scaling without a clearly discernible intermediate-time plateau. Applying harmonic transverse confinement to the phospholipids introduces a distinct plateau in $\mathrm{EAMSD}_\perp$, which becomes more pronounced and extends over a broader range of lag times as $k_\perp^*$ increases. A possible explanation is that stronger lipid confinement suppresses out-of-plane membrane fluctuations and restricts local rearrangements of the lipids surrounding the fullerene nanoparticles. These changes may stabilize transient local environments, limiting nanoparticle displacements along the bilayer normal and producing the observed plateau. At longer lag times, the nanoparticles can undergo larger transverse displacements, consistent with escape from these transiently confining environments. In the unconfined bilayer, more pronounced membrane fluctuations may continually reorganize the local lipid environment, preventing a similarly persistent plateau from developing. Transverse subdiffusion therefore remains evident throughout the investigated lag-time window.

Importantly, the intermediate-time plateau is consistent with transient dynamical caging and does not imply that the bilayer has entered a glassy or gel-like state. Under all simulated values of $k_\perp^*$, the phospholipid bilayer retains substantial lateral mobility. The effective transverse confinement experienced by the nanoparticles can be understood in terms of two potentially coupled contributions: (i) the intrinsic free-energy landscape across the bilayer, characterized by interfacial minima near the lipid headgroup–acyl-chain regions and a barrier in the hydrophobic core (see Fig. S2(b) in the Supplemental Material); and (ii) collective out-of-plane lipid fluctuations that dynamically modify the local environment. In the unconfined system, these fluctuations may disrupt persistent transverse caging. Applying transverse harmonic restraints suppresses out-of-plane lipid motion and local rearrangements, potentially making the interfacial environments more persistent even though the bilayer remains fluid. The nanoparticles may consequently undergo relatively small-amplitude displacements near the interfacial free-energy minima, while larger excursions across the bilayer core become less frequent over intermediate times. This interpretation provides a plausible physical explanation for the emergence and growth of the plateau in $\mathrm{EAMSD}_\perp$ with increasing $k_\perp^*$. 

We emphasize that the transverse ensemble-averaged mean-squared displacement ($\mathrm{EAMSD}_{\perp}$) is calculated in the laboratory (simulation-box) frame and therefore contains contributions not only from nanoparticle displacements relative to the surrounding lipid environment but also from collective membrane motions, including bilayer undulations, thickness fluctuations, and global translational motion. The application of transverse harmonic restraints to the lipid beads suppresses their out-of-plane fluctuations and can consequently damp collective membrane-normal motions. This suppression may contribute to the emergence of the intermediate-time plateau in $\mathrm{EAMSD}_{\perp}$ under confinement. Accordingly, the plateau may reflect the combined effects of suppressed collective membrane fluctuations and restricted nanoparticle motion within the evolving local lipid environment. The transient-caging mechanism discussed above should therefore be regarded as a plausible interpretation rather than the exclusive explanation for this feature. The relative contributions of collective membrane motion and nanoparticle motion with respect to the local membrane environment cannot be quantitatively separated using the laboratory-frame MSDs considered here. Such a distinction would require calculating nanoparticle displacements relative to the instantaneous local membrane midplane, which we leave for future investigation.

\begin{figure}[htb]
\includegraphics[height=6.8cm]{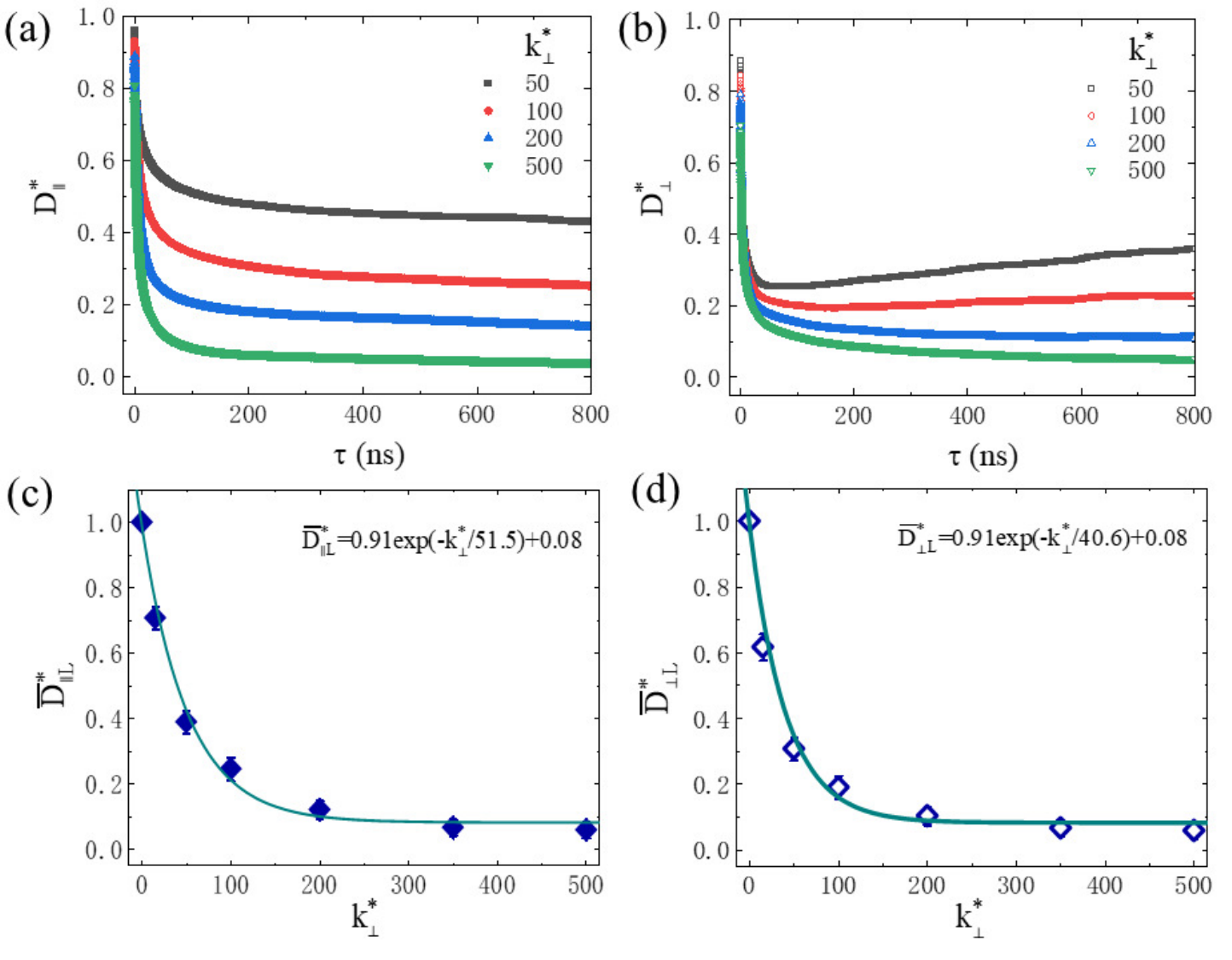}
\caption{(a) Normalized lateral diffusion coefficient $D_\parallel^*$ and (b) normalized transverse diffusion coefficient $D_\perp^*$ of fullerene nanoparticles in bilayers with different transverse constraint constants $k_\perp^*$, plotted as functions of lag time $\tau$. (c) Long-time normalized lateral diffusion coefficient $\bar{D}_{\parallel L}^*$ and (d) long-time normalized transverse diffusion coefficient $\bar{D}_{\perp L}^*$ as functions of $k_\perp^*$. The solid lines represent fitting curves.}
\end{figure}

\begin{figure}[htb]
\includegraphics[height=6.2cm]{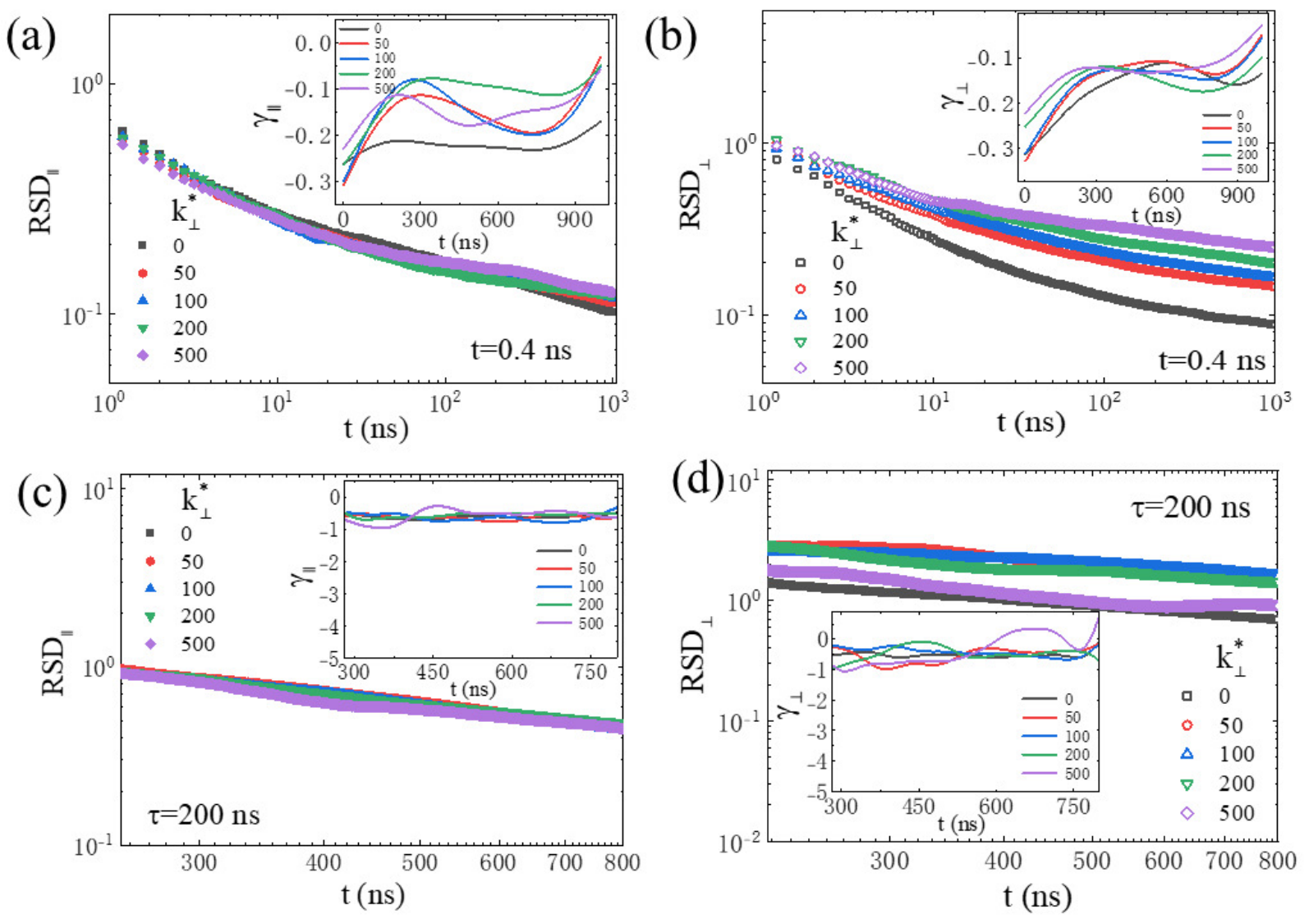}
\caption{(a)(b)Lateral and transverse RSD ($\mathrm{RSD}_\parallel$ and $\mathrm{RSD}_\perp$) of TAMSDs of fullerene nanoparticles in phospholipid bilayer subjected to different transverse constraint constants $k_\perp^*$, plotted as functions of observation time $\mathrm{t}$ at lag time of $\tau=0.4~\mathrm{ns}$. (c)(d)Lateral and transverse RSD ($\mathrm{RSD}_\parallel$ and $\mathrm{RSD}_\perp$) of TAMSDs of fullerene nanoparticles in phospholipid bilayer subjected to different transverse constraint constants $k_\perp^*$, plotted as functions of observation time $\mathrm{t}$ at lag time of $\tau=200~\mathrm{ns}$. Insets show power-law scaling exponents $\gamma$ obtained from fits to $\mathrm{RSD}(t)\sim t^{\gamma}$.}
\end{figure}

To quantitatively characterize the influence of bilayer confinement on nanoparticle diffusion, we define the normalized lateral and transverse diffusion coefficients as
\begin{equation}
D_{\parallel}^{*}
=
\frac{
\langle \Delta \mathbf r_{\parallel}^{2}(\tau) \rangle
}{
\langle \Delta \mathbf r_{\parallel}^{2}(\tau) \rangle_{0}
},\quad
D_{\perp}^{*}
=
\frac{
\langle \Delta \mathbf r_{\perp}^{2}(\tau) \rangle
}{
\langle \Delta \mathbf r_{\perp}^{2}(\tau) \rangle_{0}
},
\end{equation}
where $\langle \Delta \mathbf r_{\parallel}^{2}(\tau) \rangle_{0}$ and $\langle \Delta \mathbf r_{\perp}^{2}(\tau) \rangle_{0}$ denote the lateral and transverse EAMSD of nanoparticles in an unconfined phospholipid bilayer, respectively. Figures 4(a) and 4(b) show the lag-time dependence of the normalized lateral diffusion coefficient $D_\parallel^*$ and normalized transverse diffusion coefficient $D_\perp^*$ for nanoparticles in bilayers subjected to different transverse constraint constants. In the short-time regime, both $D_\parallel^*$ and $D_\perp^*$ decrease rapidly with increasing $\tau$, and the suppression becomes stronger as $k_\perp^*$ increases. In the long-time regime, both coefficients gradually approach constant values and form plateaus for $\tau \gtrsim 700$~ns.

We define the long-time averages of $D_\parallel^*$ and $D_\perp^*$ over the interval $700$--$800$~ns as $\bar{D}_{\parallel L}^*$ and $\bar{D}_{\perp L}^*$, respectively. Figures 4(c) and 4(d) show $\bar{D}_{\parallel L}^*$ and $\bar{D}_{\perp L}^*$ as functions of the reduced transverse constraint constant $k_\perp^*$. Fitting the simulation data yields
\begin{equation}
\bar{D}_{\parallel L}^* = 0.91 \exp(-k_\perp^*/51.5)+0.08,
\label{eq:fitpar}
\end{equation}
\begin{equation}
\bar{D}_{\perp L}^* = 0.91 \exp(-k_\perp^*/40.6)+0.08,
\label{eq:fitperp}
\end{equation}
These results show that the long-time lateral and transverse diffusion coefficient $\bar{D}_{\parallel L}^*$ and $\bar{D}_{\perp L}^*$ decay exponentially with increasing $k_\perp^*$. Compared with $\bar{D}_{\parallel L}^*$, the transverse diffusion coefficient $\bar{D}_{\perp L}^*$ exhibits a larger decay rate and a stronger suppression. Since $k_\perp^*$ characterizes the degree of transverse confinement imposed on the bilayer, it naturally exerts a stronger influence on transverse nanoparticle diffusion. Nevertheless, transverse confinement on bilayer membrane also significantly suppresses lateral diffusion of nanoparticles in the bilayer, demonstrating the strong coupling between in-plane and out-of-plane diffusion dynamics of nanoparticles.

The transverse constraint imposed on phospholipid molecules affects not only the diffusion coefficient and diffusion exponent of fullerene nanoparticles but also the fluctuations in their TAMSDs. Figures 5(a) and 5(b) show the relative standard deviations of the lateral and transverse TAMSDs, $\mathrm{RSD}_\parallel$ and $\mathrm{RSD}_\perp$, respectively, as functions of the observation time $t$ at a lag time of $\tau=0.4~\mathrm{ns}$ for different values of the transverse constraint constant $k_\perp^*$. As shown in Fig. 5(a), $k_\perp^*$ has little effect on $\mathrm{RSD}_\parallel$ at short observation times, although a modest increase becomes apparent for $t>600~\mathrm{ns}$. In contrast, Fig. 5(b) shows that $\mathrm{RSD}_\perp$ is much more sensitive to $k_\perp^*$, increasing substantially with constraint strength and decaying more slowly with observation time for $t>10~\mathrm{ns}$. These results indicate that stronger transverse constraints enhance the relative fluctuations in the transverse TAMSDs and slow their relaxation over the observation-time range examined, whereas their effect on lateral TAMSD fluctuations remains comparatively weak.

Figures 5(c) and 5(d) show $\mathrm{RSD}_\parallel$ and $\mathrm{RSD}_\perp$, respectively, at the longer lag time of $\tau=200~\mathrm{ns}$. In Fig. 5(c), both the overall magnitude and the time dependence of $\mathrm{RSD}_\parallel$ are only weakly affected by $k_\perp^*$. The curves remain relatively close and decrease with increasing observation time, approaching similar values at long times. This behavior suggests that the transverse constraint has a limited influence on lateral TAMSD fluctuations at this lag time. By contrast, Fig. 5(d) reveals a more pronounced dependence of $\mathrm{RSD}_\perp$ on $k_\perp^*$. The unconstrained case ($k_\perp^*=0$) exhibits the lowest RSD throughout the plotted range, whereas the constrained cases generally show larger RSDs. The curves for $k_\perp^*=50$, 100, and 200 display broadly similar decreasing trends, while the curve for $k_\perp^*=500$ lies below these three curves over much of the intermediate-time range and exhibits a slight upturn at the longest times. Thus, the influence of $k_\perp^*$ on transverse TAMSD fluctuations is substantial but not strictly monotonic across all constraint strengths and observation times.

Figures 5(a)-5(d) demonstrate that the effect of the transverse constraint on TAMSD fluctuations depends on both the direction of motion and the lag time. At the shorter lag time ($\tau=0.4~\mathrm{ns}$), increasing $k_\perp^*$ strongly enhances $\mathrm{RSD}_\perp$ and slows its decay, while having a much weaker effect on $\mathrm{RSD}_\parallel$. At the longer lag time ($\tau=200~\mathrm{ns}$), the lateral RSD remains relatively insensitive to the constraint, whereas the transverse RSD continues to exhibit a pronounced dependence on $k_\perp^*$. These findings indicate that the transverse constraint predominantly modulates the relative fluctuations in the transverse TAMSDs, with comparatively limited effects on lateral TAMSD fluctuations.

To quantify the observation-time dependence of the TAMSD fluctuations, we analyze the scaling behavior of the relative standard deviation (RSD), which is related to the ergodicity-breaking (EB) parameter by $\mathrm{RSD}=\sqrt{\mathrm{EB}}$, where the EB parameter is defined as the normalized variance of the TAMSD. Assuming a power-law dependence, $\mathrm{RSD}(t;\tau)\sim t^{\gamma}$, the corresponding EB parameter scales as $\mathrm{EB}(t;\tau)\sim t^{2\gamma}$. Here, $\gamma$ characterizes the rate at which the relative fluctuations of individual TAMSD measurements decay with increasing observation time (trajectory length) at a fixed lag time. For ideal Brownian diffusion, the asymptotic reference value is $\gamma=-1/2$. A less negative value indicates slower decay of the TAMSD fluctuations and, consequently, slower convergence toward a reproducible time-averaged value. The extracted effective exponents $\gamma$ are shown in the insets of Figs. 5 and 8. Because the RSD does not exhibit a single power-law dependence over the entire observation-time range, these exponents should be interpreted as local, time-dependent scaling exponents rather than constant power-law exponents.

As shown in the insets of Fig. 5, transverse confinement modifies the effective exponents $\gamma$ for both lateral and transverse nanoparticle motion. At the shorter lag time ($\tau=0.4$ ns), the exponents $\gamma$ exhibit noticeable variations with observation time, indicating that the decay of TAMSD fluctuations is not described by a single scaling law over the full time range. At the longer lag time ($\tau=200$ ns), the exponents $\gamma$ vary less strongly with observation time over the range shown. The corresponding changes in $\gamma_\parallel$ and $\gamma_\perp$ indicate that transverse lipid confinement affects the convergence of TAMSD measurements in both directions.

\subsection{\label{sec:lateral-constraint}Influence of the Lateral Constraint of Phospholipid Molecules on the Diffusion Dynamics of Fullerene Nanoparticles}

We next investigate the influence of lateral confinement of lipid molecules on the diffusion dynamics and the TAMSD fluctuations of nanoparticles within the bilayer. Figures 6(a) and 6(b) show the lag-time dependence of the $\mathrm{EAMSD}_\parallel$ and the $\mathrm{EAMSD}_\perp$ for different values of the reduced lateral constraint constant $k_\parallel^*$. For $\tau < 0.1$~ns, the $\mathrm{EAMSD}_\parallel$ and $\mathrm{EAMSD}_\perp$ curves corresponding to different $k_\parallel^*$ nearly overlap, indicating that in this short-time regime the growth of $\mathrm{EAMSD}_\parallel$ and $\mathrm{EAMSD}_\perp$ is essentially unaffected by lateral confinement. For $\tau > 0.1$~ns, however, the suppression of both $\mathrm{EAMSD}_\parallel$ and $\mathrm{EAMSD}_\perp$ becomes progressively stronger with increasing $\tau$. This behavior can be understood from the transient caging dynamics of nanoparticles by surrounding lipid molecules. At short times ($\tau < 0.1$~ns), nanoparticles diffuse within local lipid cages, and the lateral confinement has little influence on this intra-cage motion. At longer times ($\tau > 0.1$~ns), nanoparticles escape from the cages and diffuse over larger distances, where their motion becomes increasingly sensitive to the lateral restriction imposed on lipid molecules. Consequently, the larger the lag time $\tau$, the stronger the influence of $k_\parallel^*$ on both $\mathrm{EAMSD}_\parallel$ and $\mathrm{EAMSD}_\perp$.

\begin{figure}[htb]
\includegraphics[height=6.5cm]{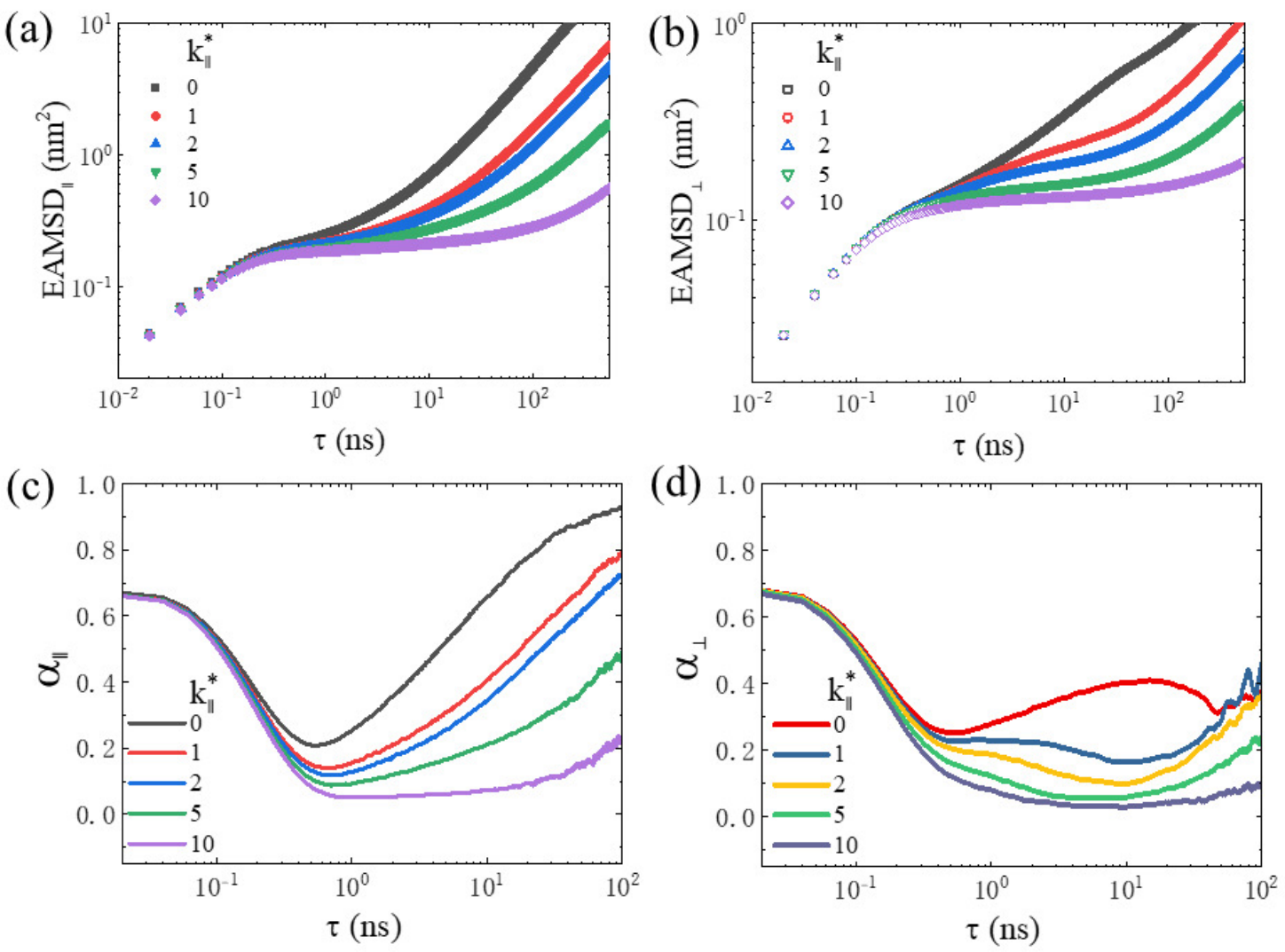}
\caption{(a) Lateral ensemble-averaged mean square displacement $\mathrm{EAMSD}_\parallel$ and (b) transverse ensemble-averaged mean square displacement $\mathrm{EAMSD}_\perp$ of fullerene nanoparticles in phospholipid bilayers subjected to different lateral constraint constants $k_\parallel^*$, plotted as functions of lag time $\tau$. (c) Lateral diffusion exponent $\alpha_\parallel$ and (d) transverse diffusion exponent $\alpha_\perp$ under the same conditions as functions of $\tau$. The vertical axis for diffusion exponent \(\alpha\) is linear; the horizontal lag-time axis is logarithmic.}
\end{figure}

\begin{figure}[htb]
\includegraphics[height=6.8cm]{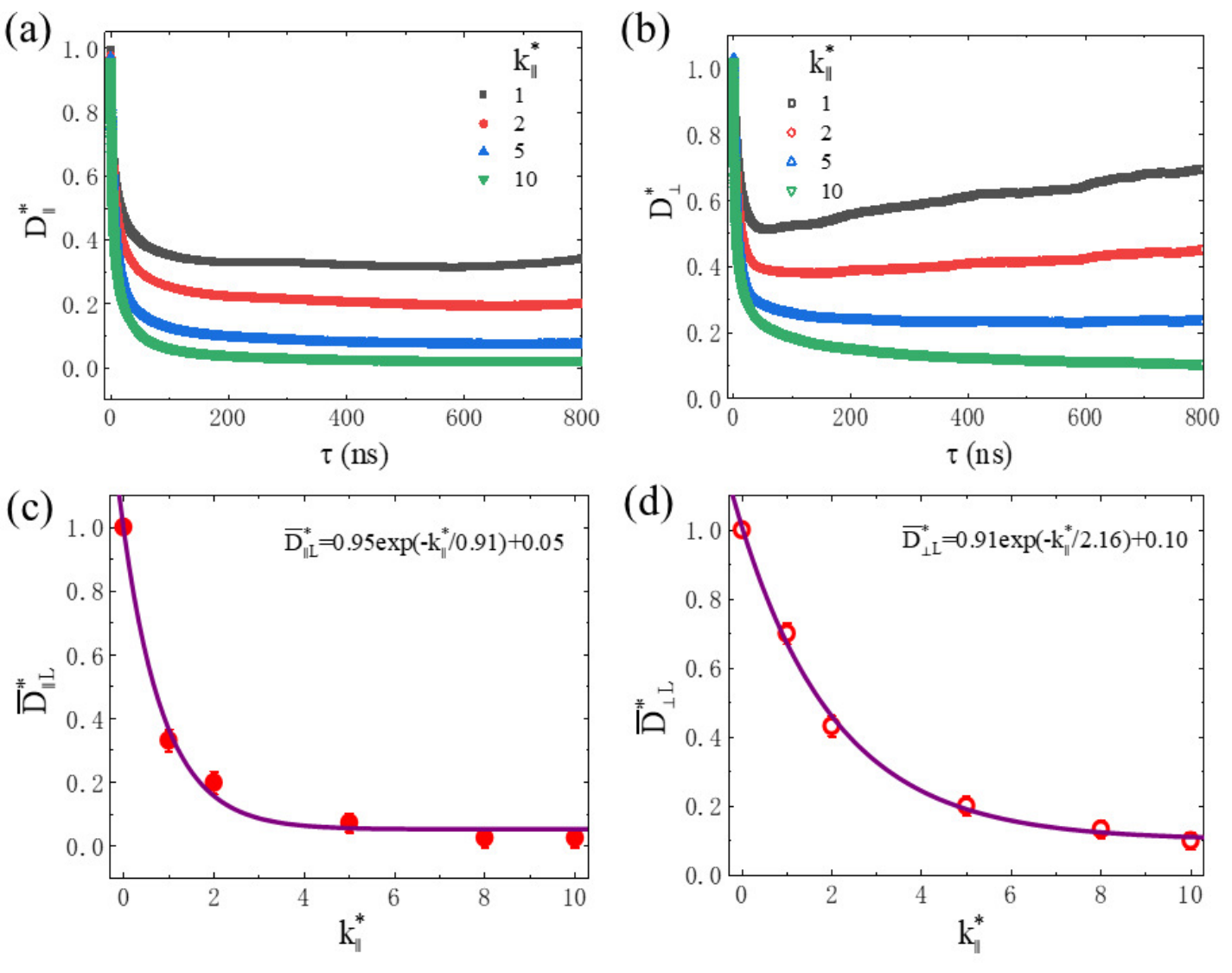}
\caption{(a) Normalized lateral diffusion coefficient $D_\parallel^*$ and (b) normalized transverse diffusion coefficient $D_\perp^*$ of fullerene nanoparticles in bilayers with different lateral constraint constants $k_\parallel^*$, plotted as functions of lag time $\tau$. (c) Long-time normalized lateral diffusion coefficient $\bar{D}_{\parallel L}^*$ and (d) long-time normalized transverse diffusion coefficient $\bar{D}_{\perp L}^*$ as functions of $k_\parallel^*$. The solid lines represent fitting curves.}
\end{figure}

Figures 6(c) and 6(d) present the lag-time dependence of the lateral diffusion exponent $\alpha_\parallel$ and the transverse diffusion exponent $\alpha_\perp$ for different values of $k_\parallel^*$. For $\tau < 0.1$~ns, the curves of $\alpha_\parallel$ and $\alpha_\perp$ nearly coincide for all $k_\parallel^*$, indicating that lateral confinement has negligible influence on the diffusion exponents in the short-time regime. Moreover, both $\alpha_\parallel$ and $\alpha_\perp$ are approximately $0.66$ at short times, further supporting the interpretation that nanoparticle motion is dominated by diffusion within transient lipid cages for $\tau < 0.1$~ns. As $\tau$ increases, the influence of $k_\parallel^*$ on $\alpha_\parallel$ and $\alpha_\perp$ gradually becomes significant. In the long-time regime, increasing $k_\parallel^*$ leads to smaller values of both $\alpha_\parallel$ and $\alpha_\perp$, indicating enhanced subdiffusive behavior under stronger lateral confinement.

Figures 7(a) and 7(b) show the lag-time dependence of the normalized lateral diffusion coefficient $D_\parallel^*$ and the normalized transverse diffusion coefficient $D_\perp^*$ for different values of $k_\parallel^*$. As $\tau$ increases, both $D_\parallel^*$ and $D_\perp^*$ decrease rapidly in the confined bilayer and eventually approach plateau values in the long-time regime. Larger values of $k_\parallel^*$ produce lower plateau values for both $D_\parallel^*$ and $D_\perp^*$, demonstrating that stronger lateral confinement suppresses nanoparticle diffusion in both directions.

To quantitatively characterize the relationship between the lateral constraint constant $k_\parallel^*$ and nanoparticle diffusion, we average $D_\parallel^*$ and $D_\perp^*$ over the long-time interval from $700$ to $800$~ns and denote the resulting averages by $\bar{D}_{\parallel L}^*$ and $\bar{D}_{\perp L}^*$, respectively. Figures 7(c) and 7(d) show the dependence of the long-time diffusion coefficients $\bar{D}_{\parallel L}^*$ and $\bar{D}_{\perp L}^*$ on the reduced lateral constraint constant $k_\parallel^*$. The solid lines represent fits to the simulation data:
\begin{equation}
\bar{D}_{\parallel L}^* = 0.95 \exp(-k_\parallel^*/0.91)+0.05,
\label{eq:fitDparL}
\end{equation}
\begin{equation}
\bar{D}_{\perp L}^* = 0.91 \exp(-k_\parallel^*/2.16)+0.10,
\label{eq:fitDperpL}
\end{equation}
These results demonstrate that the lateral constraint constant affects lateral and transverse diffusion in quantitatively different ways, though the lateral and transverse diffusion coefficient $\bar{D}_{\parallel L}^*$ and $\bar{D}_{\perp L}^*$ decay exponentially with increasing $k_\parallel^*$. Increasing $k_\parallel^*$ produces a larger overall suppression of $\bar{D}_{\parallel L}^*$, while $\bar{D}_{\perp L}^*$ exhibits a smaller suppression magnitude. This behavior originates from the quasi-two-dimensional structure of the bilayer. In such membranes, lipid molecules diffuse predominantly within the membrane plane, whereas transverse motion is comparatively weak. Consequently, constraining lipid motion laterally strongly suppresses the lateral diffusion of nanoparticles, leading to the pronounced reduction of $\bar{D}_{\parallel L}^*$ with increasing $k_\parallel^*$. Although $k_\parallel^*$ does not directly constrain transverse motion, reduced lateral lipid mobility decreases the alignment and cooperative fluctuations of hydrophobic tails between the two leaflets, thereby also suppressing the transverse diffusion coefficient $\bar{D}_{\perp L}^*$.

Comparing lateral and transverse confinement, we find that lateral confinement has a much stronger impact on nanoparticle diffusion within the membrane. When the lateral constraint constant $k_{\parallel}^*$ reaches approximately $10$, the long-time diffusion coefficient of the nanoparticles is already reduced to nearly zero. In contrast, the transverse constraint constant $k_{\perp}^*$ must exceed $500$ to produce a comparable suppression. This pronounced difference originates from the quasi-two-dimensional nature of the lipid bilayer. Both lipid molecules and embedded nanoparticles predominantly undergo lateral diffusion within the membrane plane, whereas transverse motion is considerably weaker. Consequently, even a relatively small lateral constraint is sufficient to almost completely suppress long-time nanoparticle diffusion. Although transverse confinement also reduces lateral nanoparticle mobility through coupling between in-plane and out-of-plane membrane dynamics, substantially stronger transverse constraints are required to achieve the same level of suppression.

\begin{figure}[htb]
\includegraphics[height=6.2cm]{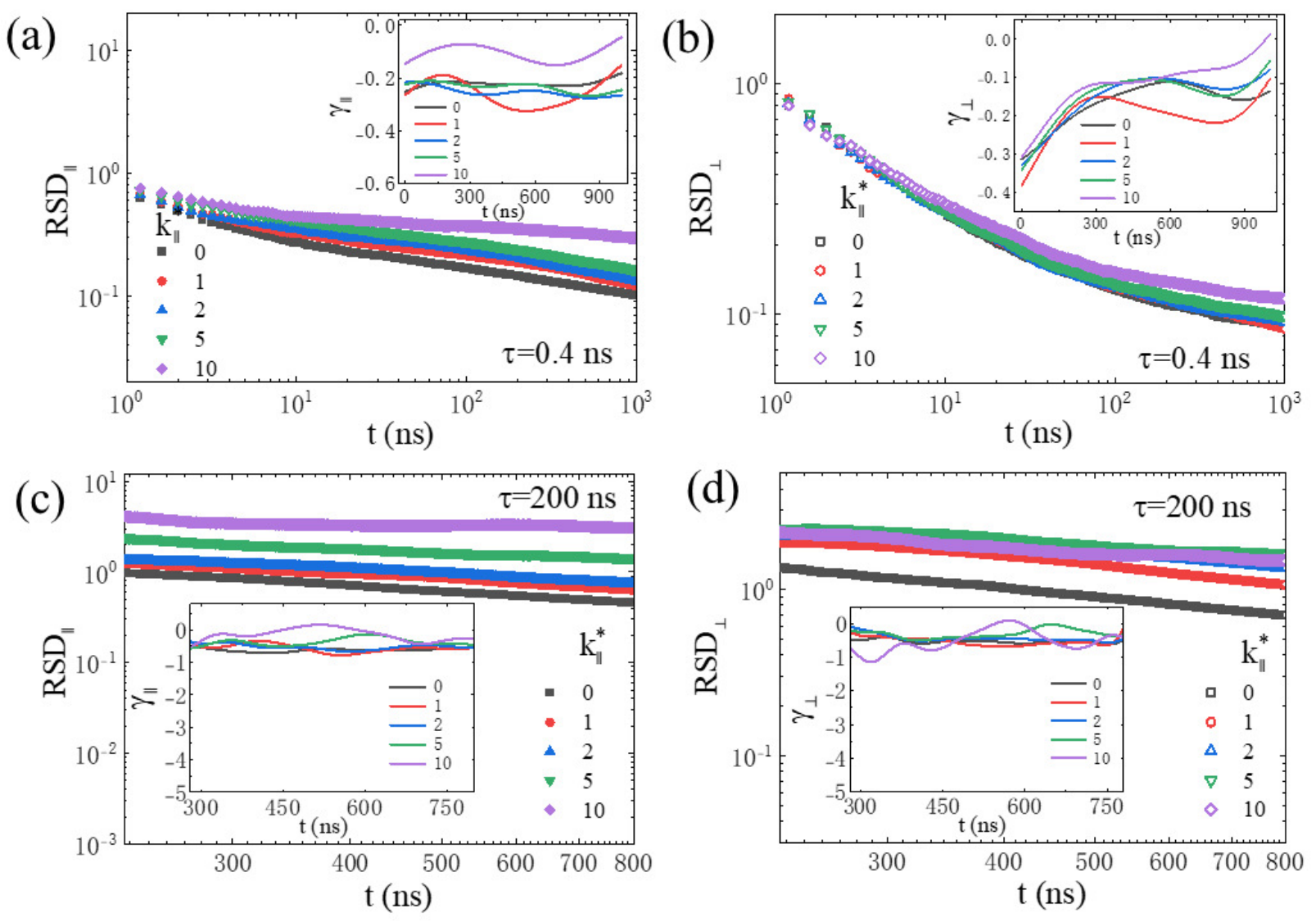}
\caption{(a)(b) Lateral and transverse RSD ($\mathrm{RSD}_\parallel$ and $\mathrm{RSD}_\perp$) of TAMSDs of fullerene nanoparticles in phospholipid bilayer subjected to different lateral constraint constants $k_\parallel^*$ as functions of observation time $\mathrm{t}$ at a lag time of $\tau=0.4~\mathrm{ns}$.(c)(d) Lateral and transverse RSD ($\mathrm{RSD}_\parallel$ and $\mathrm{RSD}_\perp$) of TAMSDs of fullerene nanoparticles in phospholipid bilayer subjected to different lateral constraint constants $k_\parallel^*$ as functions of observation time $\mathrm{t}$ at a lag time of $\tau=200~\mathrm{ns}$. Insets show power-law scaling exponents $\gamma$ obtained from fits to $\mathrm{RSD}(t)\sim t^{\gamma}$.} 
\end{figure}

The lateral constraint imposed on phospholipid molecules modulates the fluctuations in the TAMSDs of fullerene nanoparticles embedded within the bilayer. Figures 8(a) and 8(b) show the relative standard deviations of the lateral and transverse TAMSDs, $\mathrm{RSD}_\parallel$ and $\mathrm{RSD}_\perp$, respectively, as functions of the observation time $t$ at a lag time of $\tau=0.4~\mathrm{ns}$ for different values of the lateral constraint constant $k_\parallel^*$. As shown in Fig. 8(a), increasing $k_\parallel^*$ substantially increases $\mathrm{RSD}_\parallel$ throughout the observation-time window examined and slows its decay with time. These results indicate that stronger lateral constraints enhance the relative fluctuations in the lateral TAMSDs and prolong their relaxation. In contrast, $\mathrm{RSD}_\perp$ is largely insensitive to $k_\parallel^*$ at short and intermediate observation times. A slight increase in $\mathrm{RSD}_\perp$ with increasing $k_\parallel^*$ becomes apparent only for $t>100~\mathrm{ns}$ (see Fig. 8(b)). Thus, at this short lag time, the lateral constraint primarily affects fluctuations in the lateral TAMSDs, while its influence on transverse TAMSD fluctuations remains weak and becomes discernible only at long observation times.

Figures 8(c) and 8(d) show $\mathrm{RSD}_\parallel$ and $\mathrm{RSD}_\perp$, respectively, at the longer lag time of $\tau=200~\mathrm{ns}$. As shown in Fig. 8(c), $\mathrm{RSD}_\parallel$ decreases gradually with increasing observation time for all values of $k_\parallel^*$. Its magnitude increases systematically with constraint strength: the curves for $k_\parallel^*=0$, 1, and 2 remain relatively close, whereas substantially larger values occur for $k_\parallel^*=5$ and 10. In particular, the curve for $k_\parallel^*=10$ exhibits only a weak decrease over the observation-time range examined. These results indicate that stronger lateral constraints enhance the relative fluctuations in the lateral TAMSDs, with the effect becoming particularly pronounced at larger constraint strengths.

Figure 8(d) reveals a pronounced dependence of $\mathrm{RSD}_\perp$ on $k_\parallel^*$. Although $\mathrm{RSD}_\perp$ decreases with increasing observation time for all constraint strengths, its magnitude increases substantially as $k_\parallel^*$ increases. The unconstrained case ($k_\parallel^*=0$) exhibits the lowest RSD throughout the plotted range, whereas the curves for $k_\parallel^*=5$ and 10 remain relatively high and close to each other. The curves for $k_\parallel^*=1$ and 2 show more pronounced decreases with observation time. These trends indicate that stronger lateral constraints enhance the relative fluctuations in the transverse TAMSDs as well, demonstrating that constraints imposed on in-plane lipid motion can influence the trajectory-to-trajectory variability of nanoparticle motion along the bilayer normal.

Figures 8(a)-8(d) demonstrate that the influence of the lateral constraint on TAMSD fluctuations depends on both the direction of motion and the lag time. At $\tau=0.4~\mathrm{ns}$, increasing $k_\parallel^*$ primarily enhances fluctuations in the lateral TAMSDs, while its effect on transverse TAMSD fluctuations remains weak except at long observation times. At $\tau=200~\mathrm{ns}$, stronger lateral constraints enhance the relative fluctuations in both directions, with a particularly pronounced effect on the transverse TAMSDs. This contrast indicates that the impact of lateral lipid constraints on nanoparticle trajectory-to-trajectory variability is lag-time dependent and that their influence extends beyond the lateral direction.

As in Fig. 5, Fig. 8 shows that lateral confinement modifies the effective scaling exponents $\gamma$ of both lateral and transverse TAMSD fluctuations. In particular, the dependence of $\gamma_\perp$ on $k_\parallel^*$ demonstrates that lateral lipid confinement also influences the observation-time dependence of transverse nanoparticle mobility. This cross-directional response is consistent with the coupling between lateral and transverse nanoparticle dynamics in the lipid bilayer. Overall, the variations in $\gamma$ show that the convergence and reproducibility of individual TAMSD measurements depend on the lag time, observation time, and direction and strength of membrane confinement.

\subsection{\label{sec:diffusion-correlation}Correlation between the Diffusion Dynamics of Fullerene Nanoparticles and That of Phospholipid Molecules}

Because harmonic positional restraints are applied to the phospholipid molecules rather than directly to the embedded fullerene nanoparticles, the observed changes in nanoparticle transport are attributable to restraint-induced modifications of the lipid-matrix dynamics. To elucidate this connection, we analyse the ensemble-averaged mean-squared displacements of the phospholipid molecules, $\mathrm{EAMSD}_\parallel^\mathrm{Mem}$ and $\mathrm{EAMSD}_\perp^\mathrm{Mem}$, under different strengths of the transverse and lateral constraints, $k_\perp^*$ and $k_\parallel^*$, respectively, as shown in Supplementary Fig.~S7. Increasing either constraint strength suppresses lipid mobility not only along the directly constrained direction but also along the orthogonal direction. This cross-directional response indicates dynamical coupling between lateral and transverse lipid motions within the bilayer. Such coupling is consistent with the collective dynamics of the quasi-two-dimensional phospholipid matrix, through which restraint-induced changes in lipid motion can influence embedded fullerene nanoparticles via nanoparticle-lipid interactions. 

Phospholipids in fluid bilayers can exhibit anomalous diffusion and non-Gaussian displacement fluctuations arising from distinct dynamical mechanisms. Power-law trapping has been identified as a source of non-Gaussian fluctuations in lipid-bilayer dynamics~\cite{akimoto2011non}, while anomalous phospholipid diffusion has also been associated with collective membrane dynamics and viscoelastic effects~\cite{jeon2012anomalous}. Figure~9 illustrates the ensemble-level relationship between the normalized long-time diffusion coefficients of fullerene nanoparticles, $\bar{D}_{\parallel L}^*$ and $\bar{D}_{\perp L}^*$, and those of the host phospholipids, $\bar{D}_{\parallel L}^{*\mathrm{Mem}}$ and $\bar{D}_{\perp L}^{*\mathrm{Mem}}$. For both transverse and lateral constraints, varied through $k_\perp^*$ and $k_\parallel^*$, respectively, the nanoparticle and lipid long-time diffusivities exhibit a strong linear correlation, although the proportionality coefficients differ between the two constraint scenarios. This correlation supports a close dynamical connection between the mobility of the host lipid matrix and that of the embedded nanoparticles, suggesting that constraint-induced changes in lipid dynamics are reflected in nanoparticle transport.

\begin{figure}[htb]
\includegraphics[height=9.5cm]{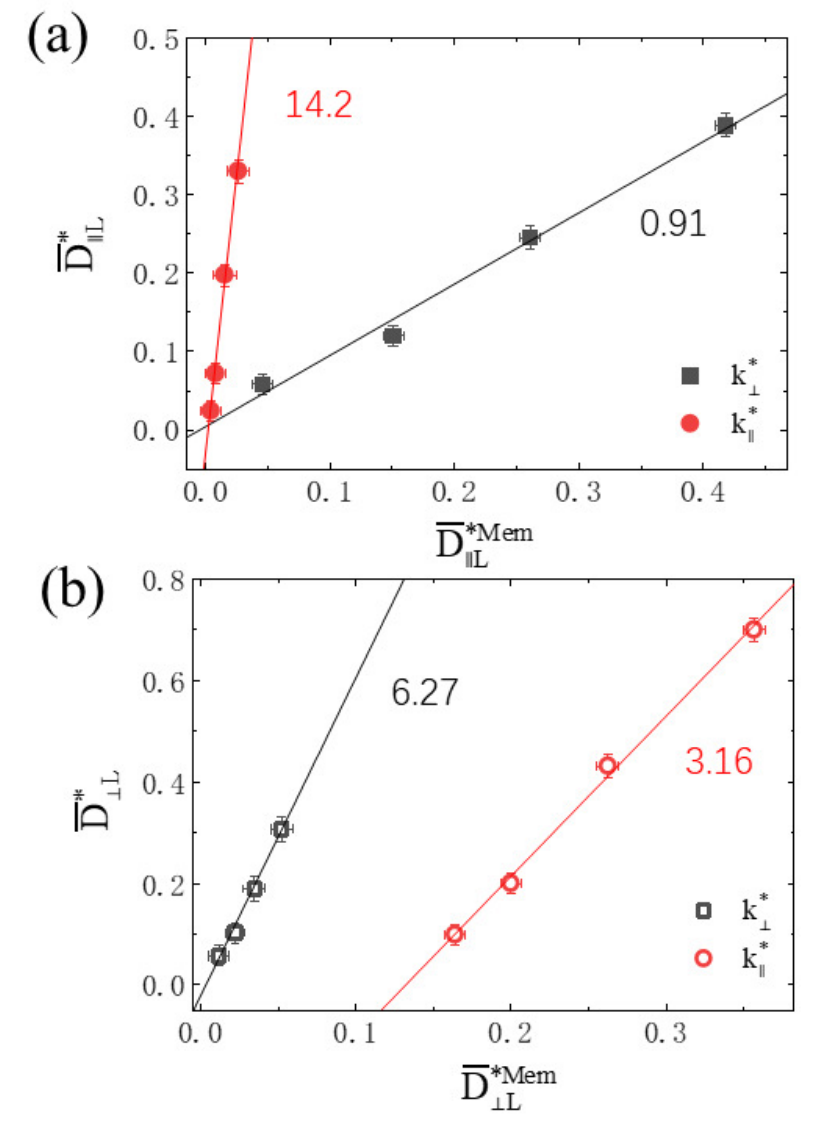}
\caption{(a) The correlation between the normalised long-time lateral diffusion coefficients of fullerene nanoparticles $\bar{D}_{\parallel L}^*$ and those of the host phospholipid molecules $\bar{D}_{\parallel L}^{*\mathrm{Mem}}$. (b) The correlation between the normalised long-time transverse diffusion coefficients of fullerene nanoparticles $\bar{D}_{\perp L}^*$ and those of the host phospholipid molecules $\bar{D}_{\perp L}^{*\mathrm{Mem}}$. The solid lines represent fitting curves. The numbers near the solid line indicate the slope of the fitted curve. Note that all plotted normalized quantities are finite-time-averaged effective transport values obtained over the $700$–$800\ \mathrm{ns}$ observation window and do not represent asymptotic infinite-time diffusion coefficients.}
\end{figure}

For systems under transverse confinement $k_\perp^*$, the fitted linear relations read
\begin{eqnarray}
\bar{D}_{\parallel L}^* &\simeq& 0.91\,\bar{D}_{\parallel L}^{*\mathrm{Mem}},\\
\bar{D}_{\perp L}^* &\simeq& 6.27\,\bar{D}_{\perp L}^{*\mathrm{Mem}}.
\end{eqnarray}
For lateral confinement $k_\parallel^*$, we obtain
\begin{eqnarray}
\bar{D}_{\parallel L}^* &\simeq& 14.2\,\bar{D}_{\parallel L}^{*\mathrm{Mem}},\\
\bar{D}_{\perp L}^* &\simeq& 3.16\,\bar{D}_{\perp L}^{*\mathrm{Mem}} - 0.42.
\end{eqnarray}

The different proportionality coefficients indicate that the relationship between lipid and nanoparticle mobility depends on the direction of confinement, potentially reflecting direction-dependent dynamical coupling across the nanoparticle–lipid interface. These linear correlations support our physical picture that the fullerene nanoparticles are not directly subjected to the harmonic positional restraints. Rather, their mobility responds to changes in the dynamical state of the surrounding lipid matrix induced by restraints applied to the phospholipids.

We emphasize that $\bar{D}_{\parallel L}^{*}$ and $\bar{D}_{\perp L}^{*}$ for nanoparticles, as well as $\bar{D}_{\parallel L}^{*\mathrm{Mem}}$ and $\bar{D}_{\perp L}^{*\mathrm{Mem}}$ for phospholipids, represent effective diffusion coefficients estimated over our finite simulation observation window of $700$–$800$ ns. Under harmonic positional restraints, lipid MSDs in the restrained directions are expected to saturate at sufficiently long lag times, such that the corresponding asymptotic diffusion coefficients vanish for any nonzero restraint strength. Accordingly, the quantities reported here characterize effective transport over the accessible simulation timescale rather than infinite-time asymptotic diffusion.

Furthermore, the observed linear correlations between nanoparticle and lipid effective diffusion coefficients reflect the covariation of their ensemble-averaged mobilities as the restraint strength is varied. Since both mobilities are influenced by the same external restraint parameter, these correlations do not, by themselves, establish direct trajectory-resolved dynamical coupling between individual nanoparticles and their neighboring lipids. Demonstrating such local coupling would require additional trajectory-based analyses, such as displacement cross-correlation functions or relative MSDs between individual nanoparticles and their surrounding lipids. These analyses are beyond the scope of the present work and remain an interesting direction for future investigation.

This work focuses primarily on the effects of bilayer confinement on nanoparticle diffusion dynamics and does not systematically investigate the influence of nanoparticle density or phospholipid species. As shown in Supplementary Fig. S4, the EAMSD curves of the nanoparticles nearly overlap at different nanoparticle densities, suggesting that the 256 fullerene nanoparticles used in the present simulations remain sufficiently dilute for nanoparticle-density effects on the measured transport dynamics to be small. Within the range of densities examined, reducing the nanoparticle density therefore does not appreciably alter the main conclusions. These results suggest that nanoparticle–phospholipid interactions dominate the observed transport behavior, while nanoparticle–nanoparticle interactions make a comparatively small contribution to the measured EAMSDs under the conditions considered.

Supplementary Fig. S5 shows the $\mathrm{EAMSD}_\parallel$ and $\mathrm{EAMSD}_\perp$, of fullerene nanoparticles in POPE, POPC, DOPC, and POPE/POPG bilayers as functions of the lag time $\tau$. The EAMSD curves nearly overlap across these distinct fluid-phase phospholipid bilayers, suggesting that the differences in lipid headgroup chemistry and composition considered here have only a limited effect on nanoparticle diffusion dynamics. This similarity may reflect comparable effective nanoparticle-lipid interactions in these fluid phosphatidylethanolamine- and phosphatidylcholine-based systems. Consistent with this interpretation, the nanoparticle spatial distributions are also similar across the bilayers, exhibiting an M-shaped density profile within the membrane (see Fig. S6 in Supplementary Material).

We emphasize that this approximate universality is limited to the fluid-phase bilayers examined here, in which the fullerenes exhibit comparable M-shaped intrabilayer density profiles. Different membrane states or compositions may produce distinct MSD–lag-time relationships. In gel-phase bilayers formed by saturated lipids, for example, reduced lipid mobility and slower relaxation of the local lipid environment could prolong nanoparticle trapping and shift dynamical crossover features toward longer lag times. Cholesterol-rich liquid-ordered domains and protein-crowded membranes may introduce additional spatial heterogeneity in local membrane mobility, potentially altering MSD scaling and the fluctuations of time-averaged transport observables. More generally, conditions that substantially modify the spatial distribution of nanoparticles within the bilayer may also change nanoparticle–lipid coupling and, consequently, the observed diffusion dynamics.

Despite these system-dependent effects, several qualitative trends identified in this work may extend to other fluid bilayers containing intramembrane-localized nanoparticles. These include the suppression of long-time diffusivity with increasing restraint strength, dynamical coupling between lateral and transverse motion, and enhanced trajectory-to-trajectory variability under certain confinement conditions. However, the quantitative values of the diffusion coefficients, the minima of the anomalous diffusion exponents, and the characteristic crossover times should be regarded as system-specific rather than universal.

\section{\label{sec:discussion_conclusion}DISCUSSION AND CONCLUSIONS}

The anomalous scaling exponents and reduced long-time diffusion coefficients observed for fullerene nanoparticles in confined phospholipid bilayers can be discussed in terms of two complementary physical concepts: transient cage trapping and spatial dynamical heterogeneity. Both concepts have been invoked to describe tracer dynamics in heterogeneous soft materials and responsive elastic media~\cite{bustos2022distributed,goswami2024anomalous}.

Within the cage-trapping picture~\cite{goswami2024anomalous}, nanoparticles undergo intermittent trapping within transient local environments formed by the surrounding phospholipids. These trapping events restrict particle displacements and can give rise to subdiffusive behavior ($\alpha<1$) over intermediate lag times. Subsequent escape from these transient environments allows larger displacements and may promote a crossover toward normal diffusion at longer times. In the present simulations, the harmonic positional restraints, characterized by the dimensionless constraint strengths $k_\parallel^*$ and $k_\perp^*$, modify the mobility of the phospholipid matrix and thereby alter the dynamical environment experienced by the embedded fullerenes. Stronger restraints suppress lipid mobility and may hinder nanoparticle rearrangements, providing a plausible explanation for the observed reduction in long-time diffusivity and enhanced subdiffusive behavior. The exponential decrease of both lateral and transverse diffusion coefficients with increasing constraint strength is consistent with this interpretation.

Complementing the cage-trapping picture, spatial heterogeneity in local lipid mobility provides a second possible explanation for the observed transport signatures, consistent with theoretical descriptions based on distributed medium viscosity~\cite{bustos2022distributed}. In such descriptions, distinct local dynamical environments contribute differently to tracer motion, potentially producing a heterogeneous ensemble of fast and slow displacements. The superposition of displacement statistics associated with these environments can give rise to non-Gaussian displacement distributions and influence the apparent scaling of the mean-squared displacement~\cite{bustos2022distributed}. In the present system, anisotropic harmonic positional restraints modify the mobility of the lipid matrix and may alter the dynamical heterogeneity experienced by the embedded nanoparticles differently along the lateral and transverse directions. This provides a possible framework for interpreting the direction-dependent changes in diffusion coefficients, anomalous scaling exponents, and fluctuations of the time-averaged mean-squared displacement (TAMSD).

Our calculations of the lipid mean-squared displacements further reveal a cross-directional response of lipid mobility: increasing the constraint strength along one direction suppresses lipid motion in both the directly constrained and orthogonal directions. This result indicates dynamical coupling between lateral and transverse lipid motions. Such coupling provides a plausible explanation for why increasing either $k_\parallel^*$ or $k_\perp^*$ suppresses nanoparticle diffusion in both directions, consistent with the influence of the restrained lipid matrix on the motion of embedded fullerenes. Coupling between distinct dynamical modes has also been investigated in crowded two-dimensional systems containing nonspherical tracers. In particular, studies of star-shaped crowders and flexible dumbbells have examined the interplay between translational and rotational diffusion and its influence on anomalous transport behavior~\cite{shin2015NJP,klett2021PRE}. Although the combined cage-trapping and heterogeneous-mobility picture offers a useful qualitative interpretation of our results, distinguishing the relative contributions of these mechanisms requires further analysis of local mobility distributions, nanoparticle displacement statistics, and trapping dynamics. Future theoretical work could explore stochastic models that incorporate memory effects and heterogeneous mobility, including fractional-Langevin-equation-based descriptions of anomalous diffusion~\cite{metzler2014anomalous}, together with an explicit treatment of nanoparticle–lipid interactions.

The RSD analysis further reveals how mechanical constraints imposed on phospholipid molecules regulate the trajectory-to-trajectory variability of fullerene nanoparticle dynamics within the bilayer. The effects of the lateral and transverse constraints are strongly direction-dependent and depend on the lag time. At the short lag time of $\tau=0.4~\mathrm{ns}$, increasing the transverse constraint strength $k_\perp^*$ predominantly enhances fluctuations in the transverse TAMSDs, as reflected by the increased $\mathrm{RSD}_\perp$ and its slower decay with observation time, while its effect on $\mathrm{RSD}_\parallel$ remains relatively weak. Conversely, increasing the lateral constraint strength $k_\parallel^*$ primarily enhances fluctuations in the lateral TAMSDs, with only a minor effect on $\mathrm{RSD}_\perp$ that becomes apparent at long observation times. These results indicate that, at short lag times, the effects of lipid constraints on TAMSD fluctuations are most pronounced along the direction in which the constraints are imposed.

Furthermore, at short lag times, the RSD of the TAMSD decays more slowly with observation time than the commonly expected \(t^{-1/2}\) reference scaling. This behavior indicates a relatively slow convergence of the time-averaged observables across independent trajectories and may reflect persistent temporal correlations in nanoparticle mobility. A possible qualitative interpretation can be provided by fluctuating-diffusivity Langevin frameworks, in which slowly decorrelating fluctuations in the local diffusivity lead to enhanced trajectory-to-trajectory variability and slow convergence of time-averaged observables \cite{akimoto2026RPP}. In the present system, such mobility fluctuations could plausibly be associated with the rearrangement of surrounding lipids and collective membrane dynamics, which continuously modify the local environment experienced by the nanoparticles. We emphasize that this interpretation is not a direct demonstration of fluctuating diffusivity, nor do we attempt to validate or distinguish among specific stochastic-process models in the present work. Further trajectory-resolved analyses and dedicated modeling would be required to establish and quantitatively characterize the underlying temporal correlations.

At the longer lag time of $\tau=200~\mathrm{ns}$, the influence of the constraints becomes more complex. The transverse constraint continues to have a stronger effect on $\mathrm{RSD}_\perp$ than on $\mathrm{RSD}_\parallel$, although the dependence of $\mathrm{RSD}_\perp$ on $k_\perp^*$ is not strictly monotonic across all constraint strengths and observation times. In contrast, increasing the lateral constraint strength enhances the RSDs in both directions, with a particularly pronounced effect on $\mathrm{RSD}_\perp$. This behavior suggests that, over long lag times, the influence of mechanical constraints extends beyond the directly constrained direction, highlighting the coupling between lateral and transverse nanoparticle dynamics mediated by the surrounding lipid matrix. Moreover, the differing RSD responses at short and long lag times demonstrate that the effects of mechanical confinement on trajectory-to-trajectory variability are timescale-dependent.

Overall, these findings show that anisotropic mechanical constraints regulate not only the average transport properties of fullerene nanoparticles but also the magnitude and relaxation of their TAMSD fluctuations. The RSD provides a complementary measure of dynamical heterogeneity that is not captured by the diffusion coefficients and diffusion exponents alone. Although stronger constraints generally enhance relative TAMSD fluctuations in the direction most directly affected, their influence on the other direction becomes more evident at longer lag times. These observations underscore the importance of considering both directional coupling and timescale dependence when characterizing nanoparticle transport in mechanically confined membranes.

Beyond the microscopic observables examined here, our findings may have broader implications for biophysical processes and bioengineering applications involving anomalous transport in lipid bilayers. Nanoparticle-based drug delivery across biological barriers is another relevant application, as the transport, cellular uptake, and intracellular trafficking of lipid and polymer nanoparticles depend on their interactions with biological membranes and other components of the cellular environment \cite{dilliard2023passive,zewail2025cell,patel2024review}. Related transport phenomena are also relevant to the lateral mobility of transmembrane proteins, receptor binding and unbinding at cell surfaces, and the membrane-associated motion of viruses and bacterial pathogens. In addition, artificial membrane platforms, including supported lipid bilayers and biomembrane-based biosensors, provide versatile interfaces for molecular recognition and sensing \cite{emerging2024biomembrane}. Such platforms motivate questions about how transport properties measured at molecular scales relate to experimentally observed behaviour over larger spatial and temporal domains.

The lateral diffusion of the nanoparticles exhibits distinct dynamical regimes over the investigated lag-time window. For \(\tau\lesssim500\) ns, the lateral diffusion exponent satisfies \(\alpha_\parallel<1\) under all investigated conditions, indicating subdiffusive motion. Within this interval, a pronounced intermediate suppression of lateral mobility occurs at \(0.2\lesssim\tau\lesssim1.5\) ns, with the minimum exponent occurring at \(\tau\simeq0.56\) ns. This behavior is consistent with transient localization of the nanoparticles within their evolving lipid environment. At longer lag times, \(\tau\gtrsim500\) ns, the lateral diffusion exponent of the unconstrained nanoparticles approaches unity, indicating a crossover toward approximately normal diffusion.

The crossover timescale is comparable in order of magnitude to the hundreds-of-nanoseconds timescales reported for the recovery of normal lateral diffusion in relatively uncrowded lipid membranes \cite{javanainen2013anomalous}. Previous studies have also reported anomalous dynamics of lipid molecules and hydration water over shorter timescales \cite{jeon2012anomalous,vonhansen2013anomalous}. These comparisons suggest that the observed dynamical regimes are compatible with the broad range of relaxation times associated with fluid lipid environments. However, because the nanoparticles and the molecular species examined in previous studies represent different dynamical probes, the corresponding timescales should not be interpreted as directly equivalent. In particular, neither the intermediate lag-time interval nor the crossover near \(500\) ns directly measures a microscopic cage lifetime or establishes a unique escape mechanism.

Our microsecond-scale simulations reveal several distinct dynamical regimes, including short-time caging-dominated subdiffusion, more pronounced intermediate-time subdiffusion consistent with intermittent trapping, and near-normal lateral diffusion at long times, whereas transverse motion remains subdiffusive over the investigated time window. An important question is how these nanoscale dynamical features manifest in macroscopic membranes at timescales exceeding seconds and spatial extents exceeding centimeters. Direct extrapolation from molecular-dynamics trajectories to such scales is nontrivial because of the substantial separation of relevant length and time scales. At the molecular scale, nanoparticle motion is influenced by transient local environments formed by surrounding lipids. At larger scales, measurements may average over many such environments, potentially attenuating the contribution of short-time anomalous dynamics to global transport observables. Nevertheless, the effects of local trapping need not disappear upon spatial averaging, particularly if membrane heterogeneities or mechanical constraints are correlated across mesoscopic domains. Whether direction-dependent fluctuations in time-averaged transport persist at larger scales will depend on the spatial organization and temporal evolution of these heterogeneities.

Real membranes also exhibit structural defects, boundaries, substrate interactions, and spatial variations in membrane tension that are not fully represented by the periodic-boundary-condition setup used here. Such features may generate heterogeneous local environments in which embedded nanoparticles experience different mobility and trapping statistics. Consequently, diffusion coefficients measured experimentally may reflect an effective average over a distribution of local transport properties rather than a single uniform dynamical environment. In this context, our simulations characterize how local mechanical constraints modify nanoparticle transport within membrane patches and how the resulting responses depend on direction. Extending these findings to macroscopic membrane behavior will require a multiscale approach that connects molecular-level interactions and lipid dynamics to mesoscopic membrane mechanics and large-scale transport. Combining molecular-dynamics simulations, coarse-grained or continuum models, and experiments will be essential for establishing when the nanoscale dynamical signatures identified here persist, are modified, or become obscured at larger scales.

In summary, nanoparticles embedded in mechanically confined phospholipid bilayers exhibit subdiffusive behavior over a broad range of lag times. Mechanical constraints imposed on the phospholipids substantially modify nanoparticle transport and trajectory-to-trajectory variability. We systematically characterize the lag-time dependence of the normalized diffusion coefficients, $D_\parallel^*$ and $D_\perp^*$, and the anomalous diffusion exponents, $\alpha_\parallel$ and $\alpha_\perp$, together with the observation-time dependence of the relative standard deviations, $\mathrm{RSD}_\parallel$ and $\mathrm{RSD}_\perp$, under tunable lateral and transverse confinement. We establish quantitative exponential scaling relations between the constraint strengths, $k_\parallel^*$ and $k_\perp^*$, and the corresponding long-time-averaged diffusion coefficients, $\bar{D}_{\parallel L}^*$ and $\bar{D}_{\perp L}^*$. These findings clarify how anisotropic mechanical confinement influences anomalous nanoparticle transport and the associated fluctuations in time-averaged dynamics. They would provide a theoretical basis for investigating transport in mechanically constrained cellular membranes and may inform the design of nanoparticle-based therapeutics, biosensors, and membrane-based platforms for cell-state detection.

\section*{Conflicts of Interest}
The authors declare no competing financial interests.

\section*{Acknowledgements}
This work was partially supported by the Key Academic Discipline Project of China University of Mining and Technology (Grant No. 2022WLXK10) and the National Natural Science Foundation of China (Grant No. 11774417).


\begin{thebibliography}{99}

\bibitem{gupta2020nanoparticle} R. Gupta, Y. Badhe, S. Mitragotri, B. Rai, Permeation of nanoparticles across the intestinal lipid membrane: dependence on shape and surface chemistry studied through molecular simulations, Nanoscale {\bf 12}, 6318 (2020).

\bibitem{turlier2019active} H. Turlier and T. Betz, Unveiling the Active Nature of Living-Membrane Fluctuations and Mechanics, Annu. Rev. Condens. Matter Phys. {\bf 10}, 213 (2019).

\bibitem{lemiere2016actin} J. Lemi{\`e}re, F. Valentino, C. Campillo, and C. Sykes, How cellular membrane properties are affected by the actin cytoskeleton, Biochimie {\bf 130},  33 (2016).

\bibitem{baumgart2014dynamics} Z. Shi, and T. Baumgart, Dynamics and instabilities of lipid bilayer membrane shapes, Adv. Colloid Interface Sci. {\bf 208}, 76 (2014).

\bibitem{fujiwara2002hop} T. Fujiwara, K. Ritchie, H. Murakoshi, K. Jacobson, and A. Kusumi, Phospholipids undergo hop diffusion in compartmentalized cell membrane, J. of Cell Biol. {\bf 157}, 1071 (2002).




\bibitem{metzler2016nonbrownian} R. Metzler, J.H. Jeon, A.G. Cherstvy, Non-Brownian diffusion in lipid membranes: Experiments and simulations, Biochim. Biophys. Acta {\bf 1858}, 2451 (2016).

\bibitem{krapf2015mechanisms} D. Krapf, Mechanisms underlying anomalous diffusion in the plasma membrane, Curr. Top. Membr. {\bf 75}, 167 (2015).

\bibitem{kneller2011communication} G.R. Kneller, K. Baczynski, M. Pasenkiewicz-Gierula, Communication: consistent picture of lateral subdiffusion in lipid bilayers: molecular dynamics simulation and exact results, J. Chem. Phys. {\bf 135}, 141105 (2011).

\bibitem{malik2025simulation} S. Malik, G. R. Kneller, M. D. Smith, J. C. Smith, Simulation and generalized Langevin equation study of lipid subdiffusion in biomembrane phases, Biophys. J. {\bf 124}, 4345 (2025).

\bibitem{molina2018crossover} D. Molina-Garcia, T. Sandev, H. Safdari, G. Pagnini, A. Chechkin, R. Metzler, Crossover from anomalous to normal diffusion: truncated power-law noise correlations and applications to dynamics in lipid bilayers, New J. Phys. {\bf 20}, 103027 (2018).

\bibitem{chai2022heterogeneous} Y.J. Chai, C.Y. Cheng, Y.H. Liao, C.H. Lin, C.L. Hsieh, Heterogeneous nanoscopic lipid diffusion in the live cell membrane and its dependency on cholesterol, Biophys. J. {\bf 121}, 3146 (2022).

\bibitem{ratto2003anomalous} T. V. Ratto, and M. L. Longo, Anomalous subdiffusion in heterogeneous lipid bilayers, Langmuir {\bf 19} 1788 (2003).





\bibitem{metzler2014anomalous} R. Metzler, J. H. Jeon, A. G. Cherstvy, and E. Barkai, Anomalous diffusion models and their properties: non-stationarity, non-ergodicity, and ageing at the centenary of single particle tracking, Phys. Chem. Chem. Phys. {\bf 16}, 24128 (2014).

\bibitem{akimoto2014statistical} T. Akimoto and T. Miyaguchi, Phase Diagram in Stored-Energy-Driven Lévy Flight, J. Stat. Phys. {\bf 157}, 515 (2014).

\bibitem{uneyama2015fluctuation} T. Uneyama, T. Miyaguchi and T. Akimoto, Fluctuation analysis of time-averaged mean-square displacement for the Langevin equation with time-dependent and fluctuating diffusivity, Phys. Rev. E {\bf 92}, 032140 (2015).

\bibitem{liang2023nonergodicity} Y. Liang, W. Wang, R. Metzler, and A. G. Cherstvy. Nonergodicity of confined superdiffusive fractional Brownian motion, Phys. Rev. E {\bf 108}, L052101 (2023).

\bibitem{akimoto2011non} T. Akimoto, E. Yamamoto, K. Yasuoka, Y. Hirano, and M. Yasui, Non-Gaussian fluctuations resulting from power-law trapping in a lipid bilayer, Phys. Rev. Lett. {\bf 107}, 178103 (2011).

\bibitem{Miyaguchi2011Intrinsic} T. Miyaguchi and T. Akimoto, Intrinsic randomness of transport coefficient in subdiffusion with static disorder, Phys. Rev. E {\bf 83}, 031926 (2011).

\bibitem{yamamoto2017sciadv} E. Yamamoto, T. Akimoto, A. C. Kalli, K. Yasuoka, M. S. P. Sansom, Dynamic interactions between a membrane binding protein and lipids induce fluctuating diffusivity, Sci. Adv. {\bf 3}, e1601871 (2017).




\bibitem{jeon2011vivo} J.-H. Jeon, V. Tejedor, S. Burov, E. Barkai, C. Selhuber-Unkel, K. Berg-Sørensen, L. Oddershede, R. Metzler, In vivo anomalous diffusion and weak ergodicity breaking of lipid granules, Phys. Rev. Lett. {\bf 106}, 048103 (2011).

\bibitem{liu2022heterogeneous} Y. Liu, X. Zheng, D. Guan, X. Jiang, G. Hu, Heterogeneous Nanostructures Cause Anomalous Diffusion in Lipid Monolayers, ACS Nano {\bf 16}, 16054 (2022).

\bibitem{horton2010development} M. R. Horton, F. Höfling, J. O. Rädler, T. Franosch, Development of anomalous diffusion among crowding proteins, Soft Matter {\bf 6}, 2648 (2010).

\bibitem{coker2019controlling} H. L. E. Coker, M. R. Cheetham, D. R. Kattnig, Y. J. Wang, S. Garcia-Manyes, M. I. Wallace, Controlling Anomalous Diffusion in Lipid Membranes, Biophys. J. {\bf 116}, 1085 (2019).




\bibitem{jeon2012anomalous} J.-H. Jeon, H. M.-S. Monne, M. Javanainen, and R. Metzler, Anomalous diffusion of phospholipids and cholesterols in a lipid bilayer and its origins, Phys. Rev. Lett. {\bf 109}, 188103 (2012).

\bibitem{bustos2022distributed} N. A. Bustos, C. M. Saad-Roy, A. G. Cherstvy, and C. E. Wagner, Distributed medium viscosity yields quasi-exponential step-size probability distributions in heterogeneous media, Soft Matter {\bf 18}, 8572 (2022).




\bibitem{wang2016dppc} Y. Wang, P. Gkeka, J. E. Fuchs, K. R. Liedl, Z. Cournia, DPPC-cholesterol phase diagram using coarse-grained Molecular Dynamics simulations, Biochim. Biophys. Acta {\bf 1858}, 2846 (2016).

\bibitem{curtis2013molecular} E. M. Curtis, C. K. Hall, Molecular dynamics simulations of DPPC bilayers using "LIME", a new coarse-grained model, J. Phys. Chem. B {\bf 117}, 5019 (2013).

\bibitem{guo2016peroxidised} Y. Guo, V. A. Baulin, F. Thalmann, Peroxidised phospholipid bilayers: insight from coarse-grained molecular dynamics simulations, Soft Matter {\bf 12}, 263 (2016).

\bibitem{siewert2004coarse} S. J. Marrink, A. H. de Vries, A. E. Mark, Coarse grained model for semiquantitative lipid simulations, J. Phys. Chem. B {\bf 108}, 750 (2004).

\bibitem{john2001coarse} J. C. Shelley, M. Y. Shelley, R. C. Reeder, S. Bandyopadhyay, and M. L. Klein, A Coarse Grain Model for Phospholipid Simulations, J. Phys. Chem. B {\bf 105}, 4464 (2001).

\bibitem{wang2010systematically} Z. J. Wang, M. Deserno, A Systematically Coarse-Grained Solvent-Free Model for Quantitative Phospholipid Bilayer Simulations, J. Phys. Chem. B {\bf 114}, 11207 (2010).

\bibitem{yahyazadeh2025microfluidic} A. Y. Shourabi, M. Iacona, M. E. Aubin-Tam, Microfluidic system for efficient molecular delivery to artificial cell membranes, Lab Chip {\bf 25}, 1842 (2025).




\bibitem{smith2018nanoparticle} D. J. Smith, L. G. Leal, S. Mitragotri, M. S. Shell, Nanoparticle transport across model cellular membranes: when do solubility-diffusion models break down?, J. Phys. D Appl. Phys. {\bf 51}, 294004 (2018).

\bibitem{badhe2023elucidating} Y. Badhe, P. Sharma, R. Gupta, B. Rai, Elucidating collective translocation of nanoparticles across the skin lipid matrix: a molecular dynamics study, Nanoscale Adv. {\bf 5}, 1978 (2023).

\bibitem{miles2024unravelling} C. M. Miles, S. Cullen, H. Kenaan, W. Gu, G. P. Andrews, G. C. Sosso, Y. Tian, Unravelling the interactions between small molecules and liposomal bilayers via molecular dynamics and thermodynamic modelling, Int. J. Pharm. {\bf 660}, 124367 (2024).

\bibitem{schlattmann2024molecular} D. Schlattmann, B. Weber, L. Wyszynski, M. Schonhoff, H. Haas, Molecular localization and exchange kinetics in pharmaceutical liposome and mRNA lipoplex nanoparticle products determined by small angle X-ray scattering and pulsed field gradient NMR diffusion measurements, Eur. J. Pharm. Biopharm. {\bf 201}, 114380 (2024).

\bibitem{parchekani2022design} J. Parchekani, A. Allahverdi, M. Taghdir, H. Naderi-Manesh, Design and simulation of the liposomal model by using a coarse-grained molecular dynamics approach towards drug delivery goals, Sci. Rep. {\bf 12}, 2371 (2022).




\bibitem{marrink2007martini} S. J. Marrink, H. J. Risselada, S. Yefimov, D. P. Tieleman, A. H. de Vries, The MARTINI Force Field: Coarse Grained Model for Biomolecular Simulations, J. Phys. Chem. B {\bf 111}, 7812 (2007).

\bibitem{monticelli2008martini} L. Monticelli, S. K. Kandasamy, X. Periole, R.G. Larson, D. P. Tieleman, S. J. Marrink, The MARTINI Coarse-Grained Force Field: Extension to Proteins, J. Chem. Theory Comput. {\bf 4}, 819 (2008).

\bibitem{monticelli2012c60} L. Monticelli, On Atomistic and Coarse-Grained Models for C60 Fullerene, J. Chem. Theory Comput. {\bf 8}, 1370 (2012).

\bibitem{murzyn2005pepg} K. Murzyn, T. Róg, M. Pasenkiewicz-Gierula, Phosphatidylethanolamine-phosphatidylglycerol bilayer as a model of the inner bacterial membrane, Biophys. J. {\bf 88}, 1091 (2005).

\bibitem{zhao2008pepg} W. Zhao, T. Rog, A. A. Gurtovenko, I. Vattulainen, M. Karttunen, Role of phosphatidylglycerols in the stability of bacterial membranes, Biochimie {\bf 90}, 930 (2008).

\bibitem{bussi2007rescale} G. Bussi, D. Donadio, M. Parrinello, Canonical sampling through velocity rescaling, J. Chem. Phys. {\bf 126}, 014101 (2007).

\bibitem{darden1993pmewald} T. Darden, D. York, L. Pedersen, Particle mesh Ewald: An $Nlog(N)$ method for Ewald sums in large systems, J. Chem. Phys. {\bf 98} 10089 (1993).

\bibitem{essmann1995pmewald} U. Essmann, L. Perera, M. L. Berkowitz, T. Darden, H. Lee, L. G. Pedersen, A smooth particle mesh Ewald method, J. Chem. Phys. {\bf 103} 8577 (1995).

\bibitem{parrinello1981press} M. Parrinello, A. Rahman, Polymorphic transitions in single crystals: A new molecular dynamics method, J. Appl. Phys. {\bf 52} 7182 (1981).




\bibitem{goswami2024anomalous} K. Goswami, A. G. Cherstvy, A. Godec, and R. Metzler, Anomalous diffusion of active Brownian particles in responsive elastic gels: Nonergodicity, non-Gaussianity, and distributions of trapping times, Phys. Rev. E {\bf 110}, 044609 (2024).







\bibitem{Miyaguchi2011Ultraslow} T. Miyaguchi and T. Akimoto, Ultraslow convergence to ergodicity in transient subdiffusion, Phys. Rev. E {\bf 83}, 062101 (2011).

\bibitem{he2008prl} Y. He, S. Burov, R. Metzler, and E. Barkai, Random Time-Scale Invariant Diffusion and Transport Coefficients, Phys. Rev. Lett. {\bf 101}, 058101 (2008).



\bibitem{shin2015NJP} J. Shin, A. G. Cherstvy, and R. Metzler, Self-subdiffusion in solutions of star-shaped crowders: non-monotonic effects of inter-particle interactions, New J. Phys. 17, 113028 (2015).

\bibitem{klett2021PRE} K. Klett, A. G. Cherstvy, J. Shin, I. M. Sokolov, and R. Metzler, Non-Gaussian, transiently anomalous, and ergodic self-diffusion of flexible dumbbells in crowded two-dimensional environments: Coupled translational and rotational motions, Phys. Rev. E 104, 064603 (2021).



\bibitem{akimoto2026RPP} T. Akimoto, J.-H. Jeon, R. Metzler, T. Miyaguchi, T. Uneyama and E. Yamamoto, Anomalous statistics in the Langevin equation with fluctuating diffusivity: from Brownian yet non-Gaussian diffusion to anomalous diffusion and ergodicity breaking, Rep. Prog. Phys. {\bf 89}, 014602 (2026).

\bibitem{dilliard2023passive} S. A. Dilliard and D. J. Siegwart, Passive, active and endogenous organ-targeted lipid and polymer nanoparticles for delivery of genetic drugs, Nat. Rev. Mater. {\bf 8}, 282 (2023).

\bibitem{zewail2025cell} M. B. Zewail, G. Yang, Y. Fan, Y. Hui, C. X. Zhao, Y. Liu, Cell Membrane-Coated Lipid Nanoparticles for Drug Delivery, Aggregate {\bf 6}, e70054 (2025).

\bibitem{patel2024review} D. Patel, J. Solanki, M.M. Kher, A. Azagury, A Review: Surface Engineering of Lipid-Based Drug Delivery Systems, Small {\bf 20}, 2401990 (2024).

\bibitem{emerging2024biomembrane} E. Selivanovitch, A. Ostwalt, Z. Chao, and S. Daniel, Emerging Designs and Applications for Biomembrane Biosensors, Annu. Rev. Anal. Chem. {\bf 17}, 339 (2024)

\bibitem{javanainen2013anomalous} M. Javanainen, H. Hammaren, L. Monticelli, J.-H. Jeon, M. S. Miettinen, H. Martinez-Seara, R. Metzler, I. Vattulainen, Anomalous and normal diffusion of proteins and lipids in crowded lipid membranes, Faraday Discuss. {\bf 161}, 397 (2012).

\bibitem{vonhansen2013anomalous} Y. von Hansen, S. Gekle, and R. R. Netz, Anomalous Anisotropic Diffusion Dynamics of Hydration Water at Lipid Membranes, Phys. Rev. Lett. {\bf 111}, 118103 (2013). 




\end{thebibliography}
\end{document}